\documentclass[apjl,twocolumn,twocolappendix,numberedappendix]{openjournal}

\usepackage{orcidlink}
\newcommand{\authorname}[2][]{\textsc{#2}\if\relax\detokenize{#1}\relax\else\,\orcidlink{#1}\fi}

\makeatletter
\def\frontmatter@title@format{\normalsize\bfseries\centering}
\def\frontmatter@authorformat{\small\scshape\centering}
\def\frontmatter@title@below{\vspace*{-2.63\baselineskip}\vspace*{0.25in}}

\makeatletter
\renewcommand\title[2][]{%
  \def\@title{#2}%
  \def\@shorttitle{#1}%
  \let\@AF@join\@title@join}
\makeatother

\usepackage{amsmath}
\usepackage{xcolor}
\usepackage{hyperref}

\DeclareUnicodeCharacter{2500}{--}
\DeclareUnicodeCharacter{2243}{\ensuremath{\simeq}}
\DeclareUnicodeCharacter{03B1}{\ensuremath{\alpha}}

\bibpunct{(}{)}{;}{a}{}{,}

\providecommand{\facilities}[1]{\par\vspace{2mm}\noindent\textit{Facilities:} #1\par}
\providecommand{\software}[1]{\par\vspace{2mm}\noindent\textit{Software:} #1\par}

\hypersetup{
  colorlinks=true,
  citecolor=blue,
  linkcolor=blue,
  urlcolor=blue
}

\newcommand{\muv}{M_{\rm UV}}
\newcommand{\rhz}{PFAC-z8}
\newcommand{\nJy}{\,{\rm nJy}}
\newcommand{\msun}{\,M_\odot}
\newcommand{\sfrunit}{\,M_\odot\,{\rm yr^{-1}}}

\shorttitle{PFAC-z8: a UV-luminous $z\approx8.7$ candidate from Roman}
\shortauthors{M. Li et al.}

\begin{document}

\title{PFAC-z8: A Compact, UV-luminous Galaxy Candidate at $z\approx8.7$ in the Roman PFAC Deep Field}

\author{
\authorname[0000-0001-6251-649X]{Mingyu Li}\altaffilmark{1},
\authorname[0000-0002-4985-3819]{Roberto Maiolino}\altaffilmark{2,3,4},
\authorname[0000-0001-8467-6478]{Zheng Cai}\altaffilmark{1},
\authorname[0009-0003-4133-0292]{Sijia Cai}\altaffilmark{1},
\authorname[0009-0009-8105-4564]{Qiao Duan}\altaffilmark{2,3},
\authorname[0000-0003-2983-815X]{Bjorn H.~C.~Emonts}\altaffilmark{5},
\authorname[0000-0003-3310-0131]{Xiaohui Fan}\altaffilmark{6},
\authorname[0009-0003-7423-8660]{Ignas Juodžbalis}\altaffilmark{7},
\authorname[0000-0002-2725-302X]{Yongming Liang}\altaffilmark{8,9},
\authorname[0000-0001-6052-4234]{Xiaojing Lin}\altaffilmark{1,10},
\authorname[0009-0006-5352-0546]{Chenrui Ma}\altaffilmark{11},
\authorname[0000-0001-9820-5773]{Robert G. Pascalau}\altaffilmark{2,3},
\authorname[0009-0008-9556-3821]{Urvi Thakurdesai}\altaffilmark{12,2},
\authorname[0000-0003-0111-8249]{Yunjing Wu}\altaffilmark{13,14},
\authorname[0000-0002-2420-5022]{Zijian Zhang}\altaffilmark{15,16,2,3},
\authorname[0009-0005-2801-6594]{Shuying Zhou}\altaffilmark{17,2,3}
}

\affiliation{
\altaffilmark{1} Department of Astronomy, Tsinghua University, Beijing 100084, People’s Republic of China\\
\altaffilmark{2} Kavli Institute for Cosmology, University of Cambridge, Madingley Road, Cambridge CB3 0HA, UK\\
\altaffilmark{3} Cavendish Laboratory, University of Cambridge, 19 JJ Thomson Avenue, Cambridge CB3 0HE, UK\\
\altaffilmark{4} Department of Physics and Astronomy, University College London, Gower Street, London WC1E 6BT, UK\\
\altaffilmark{5} National Radio Astronomy Observatory, 520 Edgemont Road, Charlottesville, VA 22903, USA\\
\altaffilmark{6} Steward Observatory, University of Arizona, 933 North Cherry Avenue, Tucson, AZ 85721, USA\\
\altaffilmark{7} Max Planck Institute for Astrophysics, Karl-Schwarzschild-Str. 1, D-85741 Garching, Germany\\
\altaffilmark{8} National Astronomical Observatory of Japan, 2-21-1 Osawa, Mitaka, Tokyo 181-8588, Japan\\
\altaffilmark{9} Institute for Cosmic Ray Research, The University of Tokyo, 5-1-5 Kashiwanoha, Kashiwa, Chiba 277-8582, Japan\\
\altaffilmark{10} Department of Astronomy, School of Science, Westlake University, Hangzhou, Zhejiang 310030, People’s Republic of China\\
\altaffilmark{11} Tsinghua Shenzhen International Graduate School, Tsinghua University, Shenzhen 518055, People’s Republic of China\\
\altaffilmark{12} Institute of Astronomy, University of Cambridge, Madingley Road, Cambridge CB3 0HA, UK\\
\altaffilmark{13} Kavli Institute for the Physics and Mathematics of the Universe (WPI), The University of Tokyo Institutes for Advanced Study, The University of Tokyo, Kashiwa, Chiba 277-8583, Japan\\
\altaffilmark{14} Center for Data-Driven Discovery, Kavli IPMU (WPI), UTIAS, The University of Tokyo, Kashiwa, Chiba 277-8583, Japan\\
\altaffilmark{15} Kavli Institute for Astronomy and Astrophysics, Peking University, Beijing 100871, People’s Republic of China\\
\altaffilmark{16} Department of Astronomy, School of Physics, Peking University, Beijing 100871, People’s Republic of China\\
\altaffilmark{17} Department of Astronomy, Xiamen University, Xiamen, Fujian 361005, People’s Republic of China
}
\email{lmytime@hotmail.com}

\begin{abstract}
We report PFAC-z8, a luminous Lyman-break galaxy candidate at $z_{\rm phot}=8.68^{+0.50}_{-0.35}$ discovered in deep commissioning images of the Nancy Grace Roman Space Telescope, in the field of its payload focus and alignment campaign (PFAC). It is one of the first $z>8$ galaxy candidates reported from Roman. It is detected at $S/N>50$ in F184, F158 and F129, drops out in F106, and is undetected in F087, implying a break of $>2.4$\,mag. Photometric redshift fitting yields $P(z>8)=0.95$, and the low-redshift and brown-dwarf solutions are strongly disfavored. We measure $M_{\rm UV}=-22.0\pm0.1$ and a UV slope of $\beta=-2.3\pm0.3$, implying an unobscured star formation rate of $\approx20$--$30\,M_\odot\,{\rm yr^{-1}}$ and an indicative stellar mass of $\sim10^{9.2}\,M_\odot$. If confirmed, \rhz\ would be among the most UV-luminous galaxies known beyond $z=8$, comparable to EGSY8p7 and brighter than GN-z11. It is also compact, with a half-light radius of 0.11\,kpc, which is 4--10 times smaller than predicted by the size-luminosity relations measured at $z\approx7$--9. Two-thirds of its light comes from a marginally resolved core, suggesting a central starburst in gas that has lost most of its angular momentum. Finding one such galaxy in the $\sim0.37$\,deg$^2$ searched ($\phi=4.0^{+9.2}_{-3.3}\times10^{-7}$\,Mpc$^{-3}$\,mag$^{-1}$) is consistent with the bright end of the $z\sim9$ UV luminosity function measured from the ground, HST and JWST, which predicts 0.5--2.5 such galaxies in this volume. PFAC-z8 shows that Roman can find such galaxies even in a single commissioning field, and planned full Roman surveys should find thousands, turning today's handful into a large statistical sample.
\end{abstract}

\keywords{High-redshift galaxies, Lyman-break galaxies, Galaxy formation, Luminosity function, Early universe}

\maketitle

\section{Introduction} \label{sec:intro}

The most UV-luminous galaxies in the early Universe reveal how quickly the first massive dark matter halos turned their gas into stars.
Before the James Webb Space Telescope (JWST), ground-based surveys of several square degrees found that the bright end of the UV luminosity function at $z\approx7$--9 may decline more slowly than a Schechter function, which would mean that mass quenching and dust attenuation were weaker in the most massive galaxies than at later times \citep{Bowler2014MNRAS.440.2810B,Bowler2020MNRAS.493.2059B}, although a Schechter form also describes the $z\sim8$ data \citep{Stefanon2019ApJ...883...99S}.
JWST has since shown that UV-luminous galaxies are more common at $z\gtrsim9$ than most pre-launch models predicted \citep[e.g.,][]{Finkelstein2024ApJ...969L...2F,Harikane2023ApJS..265....5H,Harikane2024ApJ...960...56H,Donnan2024MNRAS.533.3222D,Casey2024ApJ...965...98C,Franco2025arXiv250804791F, Carniani2024Natur.633..318C, Naidu2026OJAp....956033N}.
Proposed explanations include feedback-free starbursts \citep{Dekel2023MNRAS.523.3201D,Li2024A&A...690A.108L}, the radiation-driven removal of dust \citep{Ferrara2023MNRAS.522.3986F}, bursty star formation that scatters low-mass halos to high luminosity \citep{Mason2023MNRAS.521..497M,Shen2023MNRAS.525.3254S,Sun2023ApJ...955L..35S,Gelli2024ApJ...975..192G,Munoz2026MNRAS.547ag415M}, and a top-heavy initial mass function \citep{Inayoshi2022ApJ...938L..10I,Yung2024MNRAS.527.5929Y,Hutter2025A&A...694A.254H}.
These scenarios predict different abundances, sizes and spectra for the most luminous galaxies.
Sizes are especially telling: the most luminous galaxies at $z\gtrsim9$ range from compact systems with $r_e\lesssim100$\,pc and strong, often nitrogen-enhanced emission lines, such as GN-z11 and GHZ2, to systems several times larger \citep{Tacchella2023ApJ...952...74T,Harikane2025ApJ...980..138H,Ono2025ApJ...991..222O,Donnan2026ApJ..1002..134D,Roberts-Borsani2026MNRAS.548ag701R}.
The presence of such compact systems is particularly interesting in the context of the feedback-free starburst model, which predicts intense star formation in dense gas \citep{Dekel2023MNRAS.523.3201D,Li2024A&A...690A.108L}.

However, the bright end at $z\sim9$ is still poorly sampled.
Galaxies with $\muv\approx-22$ have number densities of only $\sim10^{-6}$\,Mpc$^{-3}$\,mag$^{-1}$ \citep{Bowler2020MNRAS.493.2059B,Kauffmann2022A&A...667A..65K,Franco2025arXiv250804791F}, so the small fields of deep JWST surveys typically contain none.
Only a handful of spectroscopically confirmed galaxies at $z>8$ reach $\muv\lesssim-21.5$, and only two approach $\muv=-22$: EGSY8p7 (CEERS-1019) at $z=8.68$ with $\muv\approx-22.1$ \citep{Zitrin2015ApJ...810L..12Z,Larson2023ApJ...953L..29L,Harikane2024ApJ...960...56H} and par0956+2847\_169 at $z=8.23$ with $\muv=-21.90$ \citep{Rojas-Ruiz2020ApJ...891..146R,Roberts-Borsani2025ApJ...983...18R}.
The others are GN-z11 at $z=10.60$, with $\muv=-21.5$ to $-21.9$ depending on the method \citep{Oesch2016ApJ...819..129O,Tacchella2023ApJ...952...74T,Tang2026ApJ..1001...38T}, and three galaxies at $z=8.5$--9.3 with $\muv=-21.6$ to $-21.7$, two of them after correction for lensing \citep{Boyett2024NatAs...8..657B,Fujimoto2024ApJ...977..250F,Harikane2024ApJ...960...56H}.
Wide-area searches from the ground \citep{Stefanon2019ApJ...883...99S,Bowler2020MNRAS.493.2059B,Kauffmann2022A&A...667A..65K,Donnan2023MNRAS.518.6011D} and with HST pure-parallel imaging \citep{Rojas-Ruiz2020ApJ...891..146R,Bagley2024ApJ...961..209B} have found more bright candidates, but spectroscopy has confirmed only about half of those targeted.
The remainder are mostly $z\approx2$--3 galaxies with strong Balmer breaks, along with occasional brown dwarfs \citep{Stefanon2017ApJ...851...43S,Livermore2018ApJ...861L..17L,Roberts-Borsani2025ApJ...983...18R,Harikane2025ApJ...980..138H}.

The Nancy Grace Roman Space Telescope is well suited for surveying such rare objects.
Its Wide Field Instrument (WFI) images 0.28\,deg$^2$ at once with 0.11\arcsec\ pixels from 0.5 to 2.3\,$\mu$m \citep{Spergel2015arXiv150303757S,Akeson2019arXiv190205569A}, and its core surveys are expected to find large numbers of galaxies at $z>8$ \citep{Waters2016MNRAS.463.3520W,Drakos2022ApJ...926..194D,Yung2023MNRAS.519.1578Y,ObservationsTimeAllocationCommittee2025arXiv250510574O,Bagley2026arXiv260309828B}.
Roman was launched on 2026 August 30.
During commissioning, it repeatedly imaged one field at high ecliptic latitude while the focus and alignment of the telescope were tuned, building up multi-band imaging whose deepest parts reach $\approx29$\,AB.
In this paper, we present \rhz, an unusually compact, UV-luminous $z>8$ galaxy candidate found in these data.
We use the Planck 2018 cosmology \citep{PlanckCollaboration2020A&A...641A...6P} and AB magnitudes throughout.
At $z=8.68$, 1\arcsec\ corresponds to 4.67\,kpc.

\section{Data} \label{sec:data}

\subsection{Roman imaging} \label{sec:imaging}

We use Dataset O of the Roman commissioning data, ``Deep Imaging and Spectroscopy in the Focus and Alignment Field''.
It consists of programs 1084 (imaging in F087, F106, F129, F158 and F184) and 1088 (slitless spectroscopy with accompanying F106 imaging), taken between 2026 October 1 and December 7 in a field centered near R.A.\ $=264^\circ$, Decl.\ $=+73^\circ$ ($l=104^\circ$, $b=+31^\circ$).
The field was observed during the payload focus and alignment campaign (PFAC), so the depth varies strongly across it and between filters, with F158 receiving by far the most exposure time.
For target selection, we retrieved the per-visit level-3 images, which STScI resamples onto a fixed grid of $4\farcm6\times4\farcm6$ ``skycells'' with 0\farcs055 pixels (processed with \textsc{romancal} v1.2.0), from the Mikulski Archive for Space Telescopes (MAST).
For each skycell and filter, we subtracted a smooth background from every visit and combined the visits with inverse-variance weights, rejecting $5\sigma$ outliers where at least three visits overlap.
We also made two half-stacks per filter, with the visits before and after 2026 October 20, to test for variability and moving objects.
This work uses the 103 skycells in the PFAC deep field with the deepest multi-band coverage, covering 1330\,arcmin$^2$ across F087, F106, F129, F158, and F184.
Table~\ref{tab:phot} lists the exposure times at the position of \rhz, which lies in a deep part of the field.

For the measurements of \rhz, we made new mosaic images of the $5\farcm5\times5\farcm5$ region around it from the calibrated level-2 exposures.
We processed all exposures that overlap this region with \textsc{romancal} v1.2.0.
After background subtraction, we flagged outliers with the pipeline's default settings and drizzled the exposures onto the pixel grid of the skycell containing \rhz, using a square kernel and \texttt{pixfrac}$\,=1.0$.
We weighted each exposure by the inverse of its median sky variance.
We use these mosaic images for all measurements of \rhz\ below.

\subsection{Photometry and photometric redshifts} \label{sec:photz}

We built empirical point spread functions (ePSFs) from the stars in each skycell, following \citet{Anderson2000PASP..112.1360A}.
The stacked ePSFs have FWHM of 0\farcs16--0\farcs19 from F087 to F184, broader than the pre-launch predictions, likely due to resampling and focus changes between visits during the campaign.
We matched all images to the F184 ePSF and used \texttt{chita} (version 0.0.3; Appendix~\ref{app:chita}) to jointly detect sources across all filters and measure their fluxes in circular apertures of radius 0\farcs15.
Photometric redshifts were fitted with \texttt{chita}, using linear combinations of 15 templates: the EAZY ``sfhz'' set \citep{Brammer2008ApJ...686.1503B} plus a template with a UV slope of $\beta=-3.2$.
The fit includes intergalactic absorption \citep{Inoue2014MNRAS.442.1805I} with the Ly$\alpha$ damping wing of \citet{Asada2025ApJ...983L...2A}, Galactic extinction of $E(B-V)=0.028$ \citep{Schlafly2011ApJ...737..103S}, a template error function, and a 5\% error floor.
The redshift probability distribution $p(z)$ is broadened by a temperature factor calibrated within \texttt{chita}.
Each source is also fitted with BT-Settl \citep{Allard2012RSPTA.370.2765A} and Sonora Bobcat \citep{Marley2021ApJ...920...85M} brown-dwarf and stellar spectra, with $T_{\rm eff}=200$--7000\,K, covering L, T and Y dwarfs.

\begin{figure*}[t]
\centering
\includegraphics[width=\textwidth]{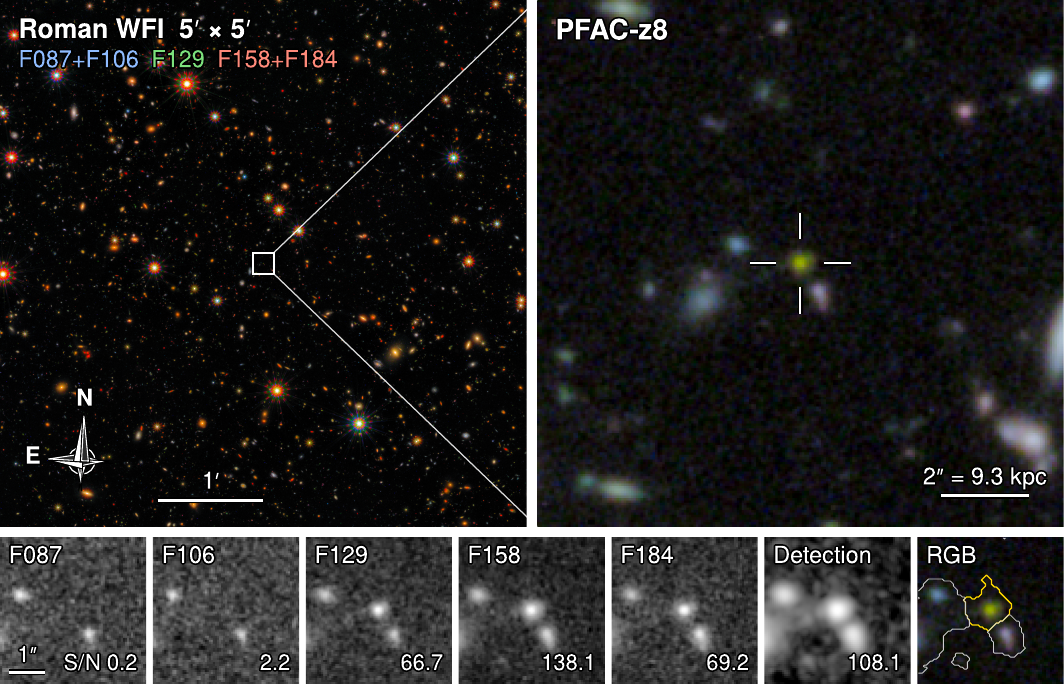}
\caption{%
Roman images of \rhz\ and its nearby field.
Top left: color composite of the $5\arcmin\times5\arcmin$ field around \rhz\ (blue: F087 and F106; green: F129; red: F158 and F184).
The hues follow the channel ratios, as in \citet{Lupton2004PASP..116..133L}.
The white square marks the $12\arcsec\times12\arcsec$ region shown at the top right, where \rhz\ is the only yellow source because it is undetected in F087 and only tentatively detected in F106.
Bottom: $4\arcsec\times4\arcsec$ stamps in each filter, labeled with the $S/N$ of the total flux (Section~\ref{sec:total}), followed by the detection image and the color image with the segments of \rhz\ (yellow) and its neighbors (gray).
North is up and east is to the left.
}
\label{fig:images}
\end{figure*}

We selected $z>7$ candidates from the photometric redshifts of all detected sources, not from color cuts, requiring a median photometric redshift $z_{50}\geq7$ and $P(z>7)\geq0.8$.
We empirically required $\chi^2$ to be worse by $\Delta\chi^2\geq9$ for the best solution at $z<6$ and by $\Delta\chi^2\geq4$ for the best star, $S/N\geq5$ in at least two filters, and $S/N<2$ in every filter blueward of the break.
Here the break lies just blueward of the bluest filter with $S/N\geq5$, so every candidate is a dropout.
We also required a variation of $<3\sigma$ between the two half-stacks in every filter, and we rejected detector artifacts, streaks, and objects near bright stars or image edges.
We name the candidate of this paper \rhz, after the PFAC field and its photometric redshift; its designation in our catalog is RHZ~J173616.22+732024.0.
\rhz\ (Figure~\ref{fig:images}) satisfies every criterion above.
We will present our sample analysis in future work.
With $\muv=-21.8$ derived from aperture photometry with a point-source aperture correction, \rhz\ is the most UV-luminous of all our $z>7$ candidates in the PFAC deep field.

\section{Results} \label{sec:results}

\subsection{Total photometry} \label{sec:total}

Four faint galaxies lie within 2\farcs4 of \rhz\ (Figure~\ref{fig:images}).
The three brightest have total F158 magnitudes of 25.8--26 and are detected in F087 and F106, so they lie in the foreground.
The fourth is faint ($m_{\rm F158}\approx28.2$) and its redshift is unconstrained.
The detection algorithm merged all of them into one blended segment, so the catalog total flux of \rhz\ (291\nJy\ in F158) could be contaminated by nearby sources.
To separate them, we fitted an $81\times81$ pixel ($4\farcs5$) F158 cutout with PSF-convolved \citet{Sersic1963BAAA....6...41S} profiles for \rhz\ and its three nearest neighbors simultaneously.
We then fixed all the shapes and fitted only the fluxes in each filter, convolving the models with that filter's ePSF.
Flux uncertainties come from repeating the same fit at 400 empty positions around the source.
Table~\ref{tab:phot} lists the resulting total fluxes.
The total F158 flux is $264.7\pm1.9$\nJy.
After subtracting the neighbors, the growth curve reaches $256$\nJy\ within a radius of 1\arcsec\ and $264$\nJy\ within 1\farcs2, consistent with the model.

The total fluxes in the two half-stacks agree within $1.9\sigma$ in F129, F158 and F184, and the F106 fluxes ($13.0\pm6.8$ and $9.7\pm8.0$\nJy) agree within $0.3\sigma$.
There is no evidence of variability or an artifact in any epoch.

\begin{deluxetable}{lcccc}
\tablecaption{Roman photometry of \rhz\label{tab:phot}}
\tablehead{
\colhead{Filter} & \colhead{$t_{\rm exp}$} & \colhead{Depth} & \colhead{$f_\nu$} & \colhead{Mag} \\
\colhead{} & \colhead{(h)} & \colhead{($5\sigma$)} & \colhead{(nJy)} & \colhead{(AB)}
}
\startdata
F087 & 1.31 & 28.2 & $0.8\pm4.0$ & $>29.0 ~(2\sigma)$ \\
F106 & 1.16 & 27.8 & $11.9\pm5.3$ & $>28.0 ~(2\sigma)$ \\
F129 & 2.21 & 28.4 & $204.2\pm3.1$ & $25.62\pm0.02$ \\
F158 & 12.20 & 28.9 & $264.7\pm1.9$ & $25.34\pm0.01$ \\
F184 & 5.39 & 28.2 & $254.1\pm3.7$ & $25.39\pm0.02$
\enddata
\tablecomments{%
$t_{\rm exp}$ is the exposure time at the position of \rhz.
Fluxes are total fluxes from the profile fit (Section~\ref{sec:total}), and the $5\sigma$ depths and the uncertainties come from the same fit at 400 empty positions.
Limits are $2\sigma$, and uncertainties exclude the absolute calibration.
}
\end{deluxetable}

\subsection{Photometric redshift} \label{sec:redshift}

\begin{figure*}[t]
\centering
\includegraphics[width=\textwidth]{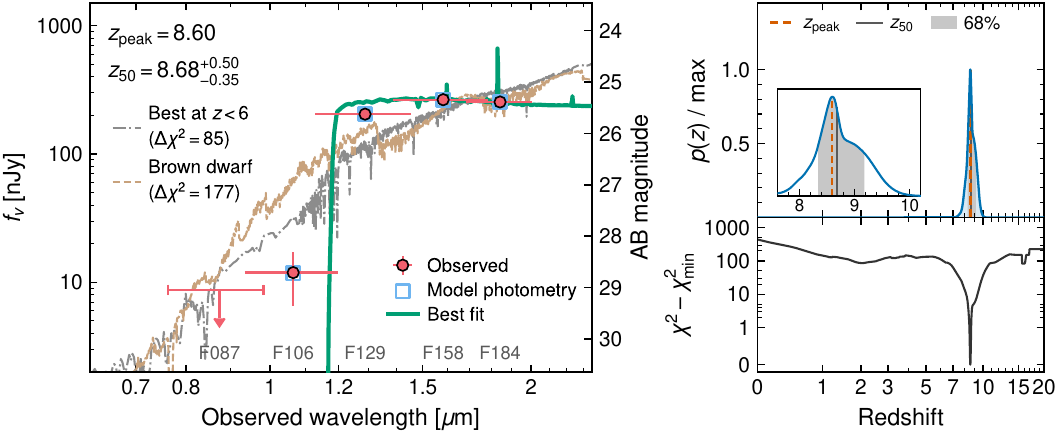}
\caption{%
SED and photometric redshift fit of \rhz.
Left: total photometry (red circles, with an arrow at the measured flux plus $2\sigma$ for $<2\sigma$ non-detection) and the best-fitting galaxy model at $z=8.60$ (thick green line), with its fluxes in the five filters (open squares).
Also shown are the best solution at $z<6$ (gray dash-dotted; a Balmer-break galaxy at $z=2.01$) and the best brown dwarf (light brown dashed; BT-Settl, 1700\,K).
Top right: redshift probability distribution, with the 68\% interval shaded, $z_{50}$ (gray line) and the peak (orange dashed line); the inset zooms in on $7.6<z<10.2$.
Bottom right: $\chi^2(z)-\chi^2_{\rm min}$.
}
\label{fig:sed}
\end{figure*}

Figure~\ref{fig:sed} shows the spectral energy distribution (SED) and photometric redshift fitting from the total photometry.
The best redshift is $z_{\rm phot}=8.68^{+0.50}_{-0.35}$ (median and 68\% interval), with a probability distribution peak at 8.60
and $P(z>8)=0.95$.
It is set by two features.
The first is the strong break between F106 and F129: $m_{\rm F106}-m_{\rm F129}>2.4$ and $m_{\rm F106}-m_{\rm F158}>2.7$ (based on the $2\sigma$ lower limit on $m_{\rm F106}$).
The second is the flux deficit of F129 relative to F158 ($m_{\rm F129}-m_{\rm F158}=0.28\pm0.02$).
This deficit places the Ly$\alpha$ break within the F129 bandpass near 1.2\,$\mu$m.
F106 is tentatively detected ($2.2\sigma$), as expected from the best-fit model: at $z=8.60$, the redshifted Ly$\alpha$ line falls at 1.17\,$\mu$m, just inside the red edge of the F106 bandpass.

The best solution at $z<6$ is a galaxy with a Balmer break at $z=2.01$.
Its fitting $\chi^2$ is worse by $\Delta\chi^2=85$, because it overpredicts F106 by $4\sigma$ and cannot reproduce the blue F158$-$F184 color.
The best brown dwarf (BT-Settl, $T_{\rm eff}=1700$\,K) is worse by $\Delta\chi^2=177$.
The brown-dwarf solution is also disfavored by the resolved profile (Section~\ref{sec:size}).
Because some brown dwarfs can pass color and SED tests, the profile is the more robust argument: a point source, as a brown dwarf would be, is excluded at $\Delta\chi^2=685$, whereas bright stars fitted in the same way prefer a point source.
The main residual risk, as in bright HST selections \citep{Roberts-Borsani2025ApJ...983...18R}, is a dusty or evolved galaxy at $z\approx2$--3 whose extreme Balmer break mimics the Lyman break.

The photometric calibration of the WFI was still being refined during commissioning, and the throughput may have changed with time, for example as ice accumulated on cold surfaces.
All level-2 exposures in our mosaics of \rhz\ were processed with \textsc{romancal} v1.2.0 and the same calibration context (CRDS \texttt{roman\_0104}), and they apply the same flux conversion to each detector and filter, with stated uncertainties of 5\%--7\%.
To test for changes with time, we made 20 partial mosaics, each from the exposures of one to four dates between 2026 October 1 and December 7, and compared the fluxes of bright, isolated sources in apertures of $0\farcs4$ radius with those in the full mosaics.
The partial mosaics agree with the full ones within 3\%, and the changes from October to December differ in sign between these filters (F129 and F158 fainter by $\approx3\%$, F184 brighter by 2\%), so there is no sign of a common loss of throughput.
To test how our results depend on the calibration, we refitted the photometry of \rhz\ with the zero point of each filter shifted by $-\delta$, 0 or $+\delta$, in all 243 combinations for the five filters.
For $\delta=0.1$\,mag, the least favorable combination (F087, F106 and F184 brighter; F129 and F158 fainter) lowers $z_{50}$ to 8.48 and $P(z>8)$ to 0.86, while the best solution at $z<6$ and the best brown dwarf remain worse by $\Delta\chi^2=55$ and 128.
For $\delta=0.2$\,mag, the same combination gives $z_{50}=8.29$, $P(z>7)=0.99$, and $\Delta\chi^2=34$ and 94, so \rhz\ would still pass all our selection criteria.
The redshift is robust because the break between F106 and F129 is far stronger than any plausible calibration error.
A 10\% error in F158 and F184 would change $\muv$ by 0.1\,mag.
The UV slope is the most sensitive quantity, because F158 and F184 are close in wavelength: a 5\% error in either filter changes $\beta$ by 0.32, and calibration uncertainties of 5\% in each filter would increase the uncertainty of $\beta$ from 0.3 to 0.5.
Breaking that degeneracy needs either data at $>2\,\mu$m or a spectrum (Section~\ref{sec:followup}).

Strong gravitational lensing by the foreground neighbors is unlikely to boost the flux much.
They are faint ($m_{\rm F158}\gtrsim25.8$) and therefore of low mass at any plausible redshift.
Following \citet{Mason2015ApJ...805...79M}, we treat each as a singular isothermal sphere.
For velocity dispersions of $\sigma\lesssim80$\,km\,s$^{-1}$ and lens redshifts of 1--3.7, each magnifies \rhz\ by $\mu\lesssim1.1$, and all together by $\lesssim1.2$.

\subsection{Morphology and size} \label{sec:size}

\begin{figure*}[t]
\centering
\includegraphics[width=\textwidth]{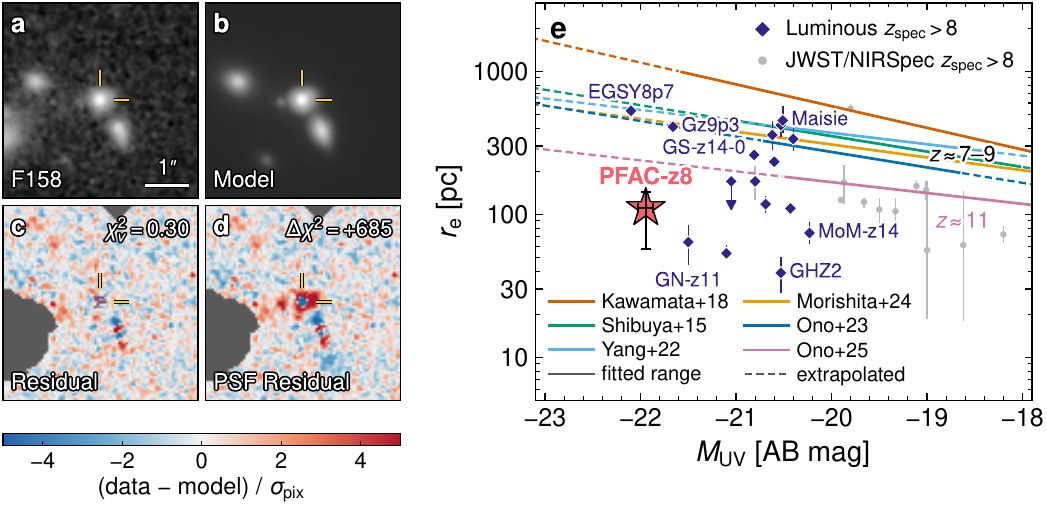}
\caption{%
Morphology and size of \rhz.
(a) F158 image, $4\farcs5$ on a side.
(b) Best-fitting model, convolved with the empirical PSF: \rhz\ as a compact core, a diffuse component and a clump to the east (Section~\ref{sec:size}), and its three nearest neighbors.
(c) Residual of this model in units of the pixel noise; gray pixels were masked.
(d) Residual of a point-source fit to \rhz.
(e) Half-light radius versus $\muv$ of galaxies at $z_{\rm spec}>8$.
The star is \rhz, with its 68\% interval.
Diamonds are the luminous galaxies of Figure~\ref{fig:context}(a) with published sizes \citep{Tacchella2023ApJ...952...74T,Ono2023ApJ...951...72O,Ono2024PASJ...76..219O,Ono2025ApJ...991..222O,Carniani2024Natur.633..318C,Schaerer2024A&A...687L..11S,Curti2025A&A...697A..89C,Kokorev2025ApJ...988L..10K,Donnan2025ApJ...993..224D,Donnan2026ApJ..1002..134D,Naidu2026OJAp....956033N,Nakane2026ApJ..1011...21N,Akins2026arXiv261206395A}, and gray points are other galaxies from \citet{Morishita2024ApJ...963....9M} and \citet{Ono2025ApJ...991..222O}.
Lines are published size-luminosity relations, labeled with their redshifts \citep{Shibuya2015ApJS..219...15S,Kawamata2018ApJ...855....4K,Yang2022ApJ...938L..17Y,Ono2023ApJ...951...72O,Morishita2024ApJ...963....9M,Ono2025ApJ...991..222O}, solid over the $\muv$ range of their samples and dashed where extrapolated.
}
\label{fig:size}
\end{figure*}

\rhz\ is compact.
To measure its structure, we built an empirical F158 PSF from 16 bright, isolated stars within $2\farcm5$, rejecting compact galaxies based on core concentration.
With this nearby empirical PSF, a single S\'ersic profile fits \rhz\ with $r_e=0\farcs05$ along the major axis ($0\farcs04$ circularized) and $n=8$, the upper limit of the fit.
It leaves a coherent excess of 2--5 times the pixel noise $0\farcs15$--$0\farcs4$ west of the core.
The light is better described by a compact core plus a diffuse S\'ersic component centered $0\farcs08$ (0.4\,kpc) west of the core, which lowers $\chi^2$ by 100 for six extra parameters.
The residual of this model shows a faint clump $0\farcs47$ (2.2\,kpc) east of the core, inside the catalog segment of \rhz\ (Figure~\ref{fig:size}a), and adding it as a point source lowers $\chi^2$ by a further 71 for three parameters.
Our fiducial model of \rhz\ therefore has three parts (Figure~\ref{fig:size}b,c).
The core, which we model as an exponential profile, carries 64\% of the F158 flux ($174\pm2$\nJy) and has $r_e=0\farcs023$ (0.11\,kpc) along its major axis, with an unconstrained axis ratio.
The diffuse component carries 32\% of the flux ($87\pm4$\nJy), with $r_e=0\farcs18$ (0.8\,kpc), $n\approx0.3$ and an axis ratio of 0.70, and the clump carries 4\% ($10.1\pm1.3$\nJy).
The total flux of the fiducial model, 271\nJy, is within 2.5\% of the value in Table~\ref{tab:phot}.
A single point source is excluded at $\Delta\chi^2=685$: it over-subtracts the core and leaves positive wings, strongest to the west (Figure~\ref{fig:size}d).
The ePSF also gives the same structure.

The diffuse component is not produced by noise or by PSF errors.
When we inject a single-S\'ersic model at 40 blank positions and refit, a second component lowers $\chi^2$ by at most 17 (95th percentile 9), versus 98 for \rhz\ in the same test.
When we fit bright stars the same way, each with a PSF built from the other stars only, so that no star is fitted with a PSF that includes itself, the second component holds a median of 0.9\% of the flux and lowers $\chi^2$ by at most 9 when scaled to the flux of \rhz, except in one star, where it fits a faint neighbor $0\farcs66$ away.
The diffuse component has consistent fluxes in the two half-stacks ($89\pm6$ and $87\pm6$\nJy), is detected in F129 and F184 ($75\pm7$ and $59\pm9$\nJy), and is not detected in F087 or F106 ($2\pm10$ and $5\pm11$\nJy).
It therefore drops out like the core and is not a foreground neighbor.

The core is only marginally resolved.
Fixing the core size at a series of values and refitting all other parameters gives $r_e=0\farcs015$--$0\farcs029$ (68\%) and $r_e<0\farcs034$ ($<0.16$\,kpc, $\Delta\chi^2=4$), and a nearly point-like core ($r_e=0\farcs006$) is worse by only $\Delta\chi^2=3.4$.
Bright stars fitted in the same way prefer a point source and, scaled to the flux of \rhz, reject a $0\farcs028$ exponential at $\Delta\chi^2\approx74$, so the PSF model can resolve this size.
We measure the half-light radius of the whole galaxy on the intrinsic (unconvolved) model of its three parts, in circular apertures about its light-weighted center: $r_e=0\farcs024^{+0\farcs007}_{-0\farcs011}$ ($0.11^{+0.03}_{-0.05}$\,kpc at $z=8.7$).
Because the clump lies opposite the diffuse component, this center falls only $0\farcs01$ from the core, and $r_e$ about the core is $0\farcs018$.
Without the clump, the center would lie $0\farcs03$ west of the core, and $r_e$ would be $0\farcs034$ about it but $0\farcs018$ about the core.
The uncertainty of $r_e$ combines noise, estimated by refitting the model injected at 40 blank positions, and PSF variations, estimated by convolving the model with each of the 16 stars in turn and refitting it with the PSF built from the other 15.
Other PSF and profile models, including a round core, give $r_e=0\farcs017$--$0\farcs038$, so the half-light radius of \rhz\ is below 0.18\,kpc in every case.

The clump is real and drops out like the core of \rhz.
A S\'ersic profile fits it slightly better than a point source ($\Delta\chi^2=13$ for four more parameters), so it may be extended, although its size is poorly constrained ($r_e\approx0\farcs1$--$0\farcs2$).
With the shapes fixed as above, the point source has $10.1\pm1.3$\nJy\ in F158, consistently in the two half-stacks ($10.0\pm2.1$ and $9.5\pm1.9$\nJy), $9.3\pm2.7$ and $9.2\pm3.2$\nJy\ in F129 and F184, and $2.8\pm3.4$ and $2.3\pm4.2$\nJy\ in F087 and F106.
It is too faint for a useful photometric redshift of its own ($P(z>7)=0.33$).
To compare the colors of the parts of \rhz\ without assuming their shapes, we subtracted the neighbors and convolved each of the F129, F158 and F184 images with the PSFs of the other two bands, so that all three share the same PSF.
In these PSF-matched images, the clump has the colors of the center of \rhz: $m_{\rm F129}-m_{\rm F158}=0.24\pm0.12$ and $m_{\rm F158}-m_{\rm F184}=-0.06\pm0.10$, against $0.25\pm0.02$ and $-0.05\pm0.02$.
At $z\approx8.7$ the $m_{\rm F129}-m_{\rm F158}$ color measures where the Lyman break falls within F129, so for a flat spectrum the clump has its break at the redshift of \rhz\ to within $\Delta z\approx0.3$.
From the source counts of the field, an unrelated source at least as bright lies this close to a given position with a probability of 10\%.
We therefore take the clump to be part of \rhz, either a star-forming clump or a small satellite, with $\muv\approx-18.4$ ($-18.9$ to $-19.5$ for the S\'ersic fits) and an unobscured SFR of $\approx1\sfrunit$.
Its spectrum is flat across F129, F158 and F184,
so its light could be dominated by continuum rather than strong line emission, which would raise one band only.

In the PSF-matched images, we find that the light around the core is slightly bluer on the west side, where the diffuse component lies: $m_{\rm F158}-m_{\rm F184}=-0.12\pm0.03$ in a half-annulus $0\farcs14$--$0\farcs39$ from the core, against $-0.05\pm0.02$ at the center and $-0.06\pm0.04$ on the east side.
Bright stars processed in the same way show that PSF errors cannot account for this difference.
If real, the bluer color of the extended light could come from ultraviolet nebular emission lines in F158 (\ion{C}{4}, \ion{He}{2}, \ion{O}{3}]) emitted by extended gas, with a combined rest-frame equivalent width of $\approx30$\,\AA\ relative to the continuum of the center, or from a redder, possibly dusty core.

\subsection{UV luminosity, slope and star formation rate} \label{sec:muv}

At $z\approx8.7$, the F158 and F184 filters sample rest-frame 1630 and 1900\,\AA, redward of Ly$\alpha$.
We take the inverse-variance-weighted mean of their total fluxes, $259.6\pm5.9$\nJy\ (including an empirical 3\% calibration floor), as the flux density at rest-frame 1500\,\AA.
This is appropriate for the measured UV slope, which is close to a flat $f_\nu$ spectrum.
Marginalizing over $p(z)$ gives $\muv=-21.94^{+0.07}_{-0.08}$.
This error is dominated by the redshift uncertainty and excludes two smaller systematic terms stated below.
Extrapolating from the mean rest-frame wavelength of the two filters, $\approx1770$\,\AA, to 1500\,\AA\ with the measured $\beta$ would brighten \rhz\ by $0.05\pm0.05$\,mag, and the structural models of Section~\ref{sec:size} change its total flux by up to 4\% (0.04\,mag).
We therefore adopt $\muv=-22.0\pm0.1$.
The F158$-$F184 color gives a UV slope of $\beta=-2.3\pm0.3$ ($\pm0.5$ for a 5\% calibration uncertainty in each filter; Section~\ref{sec:redshift}), typical of luminous $z\sim9$ galaxies and consistent with little dust \citep[e.g.,][]{Ferrara2023MNRAS.522.3986F}.
The UV luminosity, $L_\nu=2.6\times10^{29}$\,erg\,s$^{-1}$\,Hz$^{-1}$, corresponds to an unobscured star formation rate of ${\rm SFR_{UV}}\approx30\sfrunit$ for a \citet{Salpeter1955ApJ...121..161S} IMF \citep{Madau2014ARA&A..52..415M}, or $\approx19\sfrunit$ for a \citet{Chabrier2003PASP..115..763C} IMF.
For the whole galaxy ($r_e=0.11$\,kpc), the star formation rate surface density is $\Sigma_{\rm SFR}={\rm SFR}/(2\pi r_e^2)\approx240\msun\,{\rm yr^{-1}\,kpc^{-2}}$ (Chabrier) if we assume the UV emission is entirely contributed by star formation.

Only the rest-frame UV is detected, and it traces mainly the stars formed in the last $\sim100$\,Myr, so the stellar mass of \rhz\ is poorly constrained from SED fitting.
We instead estimate it using a few scaling relations, all for a Chabrier-like IMF.
The $\muv$--$M_\star$ relation that \citet{Rojas-Ruiz2025ApJ...985...80R} fitted at $z=7$--9 using NIRSpec spectra of galaxies as bright as $\muv\approx-22.4$ gives $\log(M_\star/\msun)=9.5$, with an intrinsic scatter of 0.45\,dex.
The relations of \citet{Stefanon2021ApJ...922...29S} at $z\sim8$ and 9, extrapolated to $\muv=-22.0$ and converted from their Salpeter IMF, give $\log(M_\star/\msun)=9.1$--9.3.
Forming stars at the current rate for 50--100\,Myr gives $\log(M_\star/\msun)=9.0$--9.3.
Galaxies of similar luminosity at $z>8$ whose JWST photometry reaches the rest-frame optical have $\log(M_\star/\msun)=9.1$--9.5: GN-z11 ($9.1\pm0.3$; \citealt{Tacchella2023ApJ...952...74T}), Gz9p3 ($9.2^{+0.1}_{-0.2}$; \citealt{Boyett2024NatAs...8..657B}) and EGSY8p7 ($9.5\pm0.3$; \citealt{Larson2023ApJ...953L..29L}).
We adopt the median of these estimates, an indicative $\log(M_\star/\msun)\approx9.2$, with an uncertainty of at least 0.5\,dex.
It implies a specific star formation rate of $\approx10^{-7.9}$\,yr$^{-1}$, similar to those of GN-z11 and EGSY8p7 \citep{Tacchella2023ApJ...952...74T,Larson2023ApJ...953L..29L}, and a stellar mass surface density of $\Sigma_\star=M_\star/(2\pi r_e^2)\approx10^{10.3}\msun$\,kpc$^{-2}$.
Table~\ref{tab:props} summarizes the properties of \rhz.

\begin{deluxetable*}{lc}
\tablecaption{Properties of \rhz\label{tab:props}}
\tablehead{\colhead{Quantity} & \colhead{Value}}
\startdata
R.A., Decl.\ (J2000) & 17:36:16.22, +73:20:24.2 \\
 & 264.067583, +73.340056 \\
$z_{\rm phot}$ (median, 68\%) & $8.68^{+0.50}_{-0.35}$ \\
$z_{\rm phot}$ (peak of $p(z)$) & 8.60 \\
$P(z>8)$ & 0.95 \\
Absolute UV magnitude $\muv$ & $-22.0\pm0.1$ \\
UV slope $\beta$ (F158$-$F184) & $-2.3\pm0.3$ \\
${\rm SFR_{UV}}$ (Chabrier; Salpeter) & 19; $30\sfrunit$ \\
$\log(M_\star/\msun)$ (indicative; Chabrier) & $\approx9.2\pm0.5$ \\
$r_e$ (F158, whole galaxy) & $0\farcs024^{+0\farcs007}_{-0\farcs011}$ ($0.11^{+0.03}_{-0.05}$\,kpc) \\
$r_e$ (F158, core) & $0\farcs023$ ($0.11$\,kpc); $<0\farcs034$ ($2\sigma$) \\
Core fraction of the F158 flux & 0.64 \\
East clump: F158 flux; offset & $10.1\pm1.3$\nJy; $0\farcs47$ (2.2\,kpc)
\enddata
\tablecomments{$\muv$ and the SFR are marginalized over $p(z)$ and not corrected for dust or lensing. The stellar mass is an indicative estimate (Section~\ref{sec:muv}). For the core, we give the best-fit $r_e$ and its $2\sigma$ upper limit ($\Delta\chi^2=4$; Section~\ref{sec:size}).}
\end{deluxetable*}

\section{Discussion} \label{sec:discussion}

\subsection{Among the most luminous galaxies beyond $z=8$} \label{sec:census}

Figure~\ref{fig:context}(a) compares \rhz\ with the most UV-luminous spectroscopically confirmed galaxies at $z_{\rm spec}>8$, each with the $\muv$ from its own discovery or confirmation paper.
\rhz\ is comparable in brightness to EGSY8p7, at $z=8.68$ with $\muv\approx-22.1$ \citep{Harikane2024ApJ...960...56H}, which may be magnified by a factor of $\sim1.8$ by foreground galaxies \citep{Roberts-Borsani2016ApJ...823..143R}.
par0956+2847\_169, found in HST pure-parallel imaging \citep{Rojas-Ruiz2020ApJ...891..146R} and confirmed at $z=8.23$ with NIRSpec \citep{Roberts-Borsani2025ApJ...983...18R}, is about as luminous as \rhz, with $\muv=-21.90$\footnote{We use the HST photometry of the discovery paper, $H_{160}=25.33$ \citep{Rojas-Ruiz2020ApJ...891..146R}, at the NIRSpec redshift.
\citet{Roberts-Borsani2025ApJ...983...18R} give $H_{160}=24.9$ and $\muv=-22.34$, but in the HST images the galaxy is blended with its $z=8.205$ companion, 0.63\arcsec\ away, and with a foreground galaxy without a Lyman break, 0.55\arcsec\ away.
Fitting the three together, we measure $H_{160}=25.30$ for the galaxy alone and reach $\muv\approx-22.3$ only when the light of the foreground galaxy is added, so the brighter value could include it by mistake.}; it has a stellar mass of $\sim10^{10}\msun$ \citep{Rojas-Ruiz2026ApJ..1000..285R}.
\rhz\ is brighter than GN-z11, whose $\muv$ ranges from $-21.5$ \citep{Bunker2023A&A...677A..88B} to $-21.9$ \citep{Tang2026ApJ..1001...38T} depending on the method, and than the lensing-corrected Gz9p3 at $z=9.31$ \citep[$\muv=-21.66$;][]{Boyett2024NatAs...8..657B}.
It is also about a magnitude brighter than every galaxy confirmed at $z>12$, all of which have $\muv\gtrsim-21.1$ \citep{Castellano2024ApJ...972..143C,Carniani2024Natur.633..318C,Naidu2026OJAp....956033N,Donnan2026ApJ..1002..134D,Akins2026arXiv261206395A}.
Different methods (spectra versus photometry, aperture versus total fluxes, deblending) change $\muv$ by up to $\sim0.5$\,mag for the same object.
The comparison should therefore be read as placing \rhz\ among the most luminous galaxies known at $z>8$, not as a strict ranking.

\subsection{Number density} \label{sec:density}

\begin{figure*}[t]
\centering
\includegraphics[width=\textwidth]{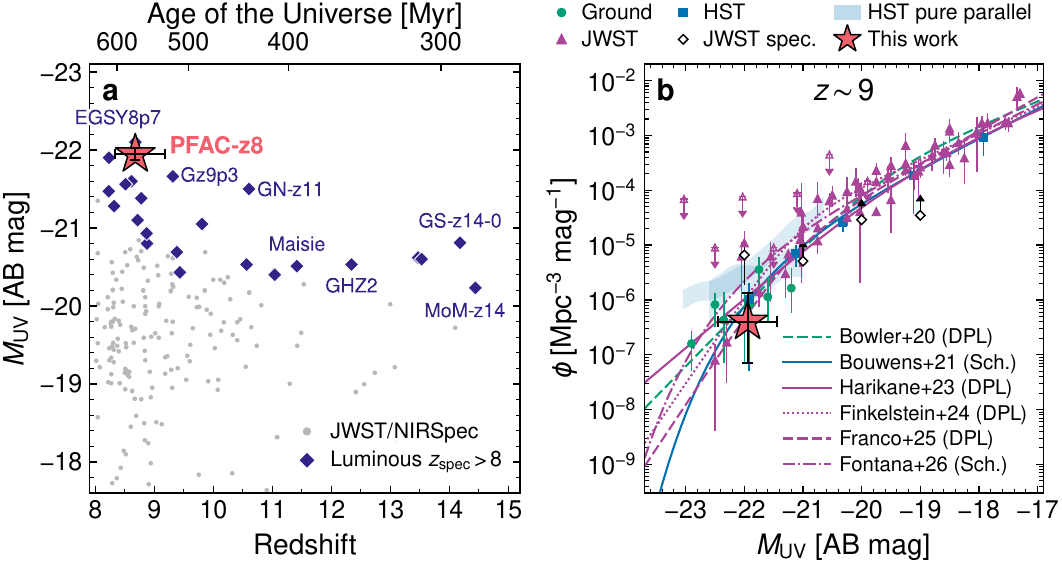}
\caption{%
(a) $\muv$ versus redshift for galaxies at $z_{\rm spec}>8$, with \rhz\ (star) at its $z_{50}$.
Gray points are galaxies with NIRSpec redshifts from the DAWN JWST Archive \citep{Heintz2025A&A...693A..60H,deGraaff2025A&A...697A.189D} and from \citet{Harikane2024ApJ...960...56H,Harikane2025ApJ...980..138H}, \citet{Fujimoto2024ApJ...977..250F}, \citet{Tang2026ApJ..1001...38T}, \citet{Donnan2026arXiv261012322D} and \citet{Roberts-Borsani2025ApJ...983...18R}.
Dark blue diamonds are the most luminous confirmed galaxies, each with the $\muv$ from its own paper \citep{Rojas-Ruiz2020ApJ...891..146R,Bunker2023A&A...677A..88B,Boyett2024NatAs...8..657B,Carniani2024Natur.633..318C,Castellano2024ApJ...972..143C,Fujimoto2024ApJ...977..250F,Harikane2024ApJ...960...56H,Curti2025A&A...697A..89C,Donnan2025ApJ...993..224D,Kokorev2025ApJ...988L..10K,Ono2025ApJ...991..222O,Roberts-Borsani2025ApJ...983...18R,Schouws2025ApJ...988...19S,Akins2026arXiv261206395A,Donnan2026arXiv261012322D,Donnan2026ApJ..1002..134D,Harikane2026arXiv260121833H,Naidu2026OJAp....956033N,Tang2026ApJ..1001...38T}; for par0956+2847\_169 see Section~\ref{sec:census}.
(b) The rest-UV luminosity function at $z\sim9$, with \rhz\ as the star (Section~\ref{sec:density}).
Symbols are binned measurements from the ground \citep[green;][]{Stefanon2019ApJ...883...99S,Bowler2020MNRAS.493.2059B,Kauffmann2022A&A...667A..65K}, HST \citep[blue;][]{Bouwens2021AJ....162...47B}, JWST photometry \citep[purple;][]{Donnan2023MNRAS.518.6011D,Harikane2023ApJS..265....5H,Leung2023ApJ...954L..46L,Perez-Gonzalez2023ApJ...951L...1P,Adams2024ApJ...965..169A,Donnan2024MNRAS.533.3222D,Finkelstein2024ApJ...969L...2F,Willott2024ApJ...966...74W,Franco2025arXiv250804791F,Guo2026Sci...392y9404G} and JWST spectroscopy \citep[open diamonds;][]{Harikane2024ApJ...960...56H}.
The points of \citet{Guo2026Sci...392y9404G} are at $z\sim9$--12, and the blue band shows the HST pure-parallel results \citep{Finkelstein2022ApJ...928...52F,Bagley2024ApJ...961..209B}.
Lines are published Schechter and double-power-law fits \citep{Bowler2020MNRAS.493.2059B,Bouwens2021AJ....162...47B,Harikane2023ApJS..265....5H,Finkelstein2024ApJ...969L...2F,Franco2025arXiv250804791F,Fontana2026arXiv261012121F}.
}
\label{fig:context}
\end{figure*}

We count \rhz\ over the part of the field that all five filters cover, where an object like it could have been selected.
This region covers 1330\,arcmin$^2$ (0.37\,deg$^2$) of the 103 skycells, and in almost all of it the F106 exposure time is at least a quarter of that at the position of \rhz, so the observed break would still be measured at $>2\sigma$.
Where the F106 exposure time is a quarter of that at \rhz, its $2\sigma$ depth is 28.1\,mag, so a break of $>1$\,mag could be measured down to $\muv\approx-20.5$ for a similar SED.
The comoving volume at $8.5<z<9.5$ is $2.5\times10^6$\,Mpc$^3$.
Within this area, \rhz\ is the only candidate with $\muv<-21.5$ and $z_{50}>8$.
One galaxy in a bin of width $\Delta\muv=1$ centered on $-22$ corresponds to $\phi=4.0^{+9.2}_{-3.3}\times10^{-7}$\,Mpc$^{-3}$\,mag$^{-1}$, using the $1\sigma$ Poisson interval of \citet{Gehrels1986ApJ...303..336G}.
This is a lower limit in the sense that we have not corrected for incompleteness, although a source this bright is far above the detection limits.
Figure~\ref{fig:context}(b) shows that this value agrees with the binned $z\sim9$ luminosity functions from the ground, HST and JWST.
Integrating the published fits over our volume predicts $N(\muv\leq-21.9)=0.46$ \citep{Franco2025arXiv250804791F}, 0.73 \citep{Bouwens2021AJ....162...47B}, 0.97 \citep{Bowler2020MNRAS.493.2059B}, 1.03 \citep{Finkelstein2024ApJ...969L...2F}, 1.55 \citep{Harikane2023ApJS..265....5H} and 2.45 \citep{Fontana2026arXiv261012121F} galaxies.
Finding one is therefore expected.
A single object cannot yet distinguish the shape of the bright end: the two Schechter fits predict 0.73 and 2.45 galaxies, and the four double-power-law fits 0.46--1.55.
Nor does it show, at $z\approx9$, the excess of bright galaxies over pre-JWST models that is seen at higher redshifts.
This agrees with JWST results that the excess emerges only at $z\gtrsim9$--10 \citep{Franco2025arXiv250804791F}, and with the feedback-free model, in which it grows from $z\sim9$ toward higher redshifts \citep{Li2024A&A...690A.108L}.

\subsection{Compactness} \label{sec:compact}

\rhz\ lies below every published rest-frame UV size-luminosity relation at $z\gtrsim7$ \citep[Figure~\ref{fig:size}e; e.g.,][]{Shibuya2015ApJS..219...15S,Kawamata2018ApJ...855....4K,Yang2022ApJ...938L..17Y,Ono2023ApJ...951...72O,Morishita2024ApJ...963....9M,Ono2025ApJ...991..222O}.
It is 0.3--1.5\,mag brighter than the brightest galaxies those relations were fitted to.
Extrapolated to the luminosity of \rhz, the relations measured at $z\approx7$--9 predict $r_e=0.44$--1.1\,kpc \citep{Shibuya2015ApJS..219...15S,Kawamata2018ApJ...855....4K,Yang2022ApJ...938L..17Y,Ono2023ApJ...951...72O,Morishita2024ApJ...963....9M}, 4--10 times the size of \rhz.
These offsets, 0.6--1.0\,dex, are 2--3.4 times the $\approx0.3$\,dex scatter of galaxies about the relations \citep{Kawamata2018ApJ...855....4K,Morishita2024ApJ...963....9M}.
Even the two relations whose samples reach $\muv\approx-21.7$, and so need only a 0.3\,mag extrapolation, predict 1.1 and 0.46\,kpc \citep{Kawamata2018ApJ...855....4K,Morishita2024ApJ...963....9M}.
The relation that \citet{Ono2025ApJ...991..222O} measured at $z=9.5$--13 (median $z\approx11$), where galaxies are smaller at fixed luminosity, comes closest: extrapolated by 1.5\,mag, it predicts $0.24$\,kpc, still twice the size of \rhz.

The most luminous galaxies at $z\gtrsim9$ seem to divide into very compact systems ($r_e\lesssim100$\,pc) with strong, often nitrogen-enhanced emission lines, such as GN-z11 and GHZ2, and more extended systems ($r_e\approx200$--500\,pc) with weak lines \citep{Tacchella2023ApJ...952...74T,Harikane2025ApJ...980..138H,Ono2025ApJ...991..222O,Donnan2026ApJ..1002..134D,Roberts-Borsani2026MNRAS.548ag701R}.
Computed in the same way as for \rhz\ (Section~\ref{sec:muv}), from the $\muv$ and $r_e$ in Figure~\ref{fig:size}e, the extended systems have $\Sigma_{\rm SFR}\approx4$--$16\msun\,{\rm yr^{-1}\,kpc^{-2}}$, and the most compact, GN-z11 and GHZ2, have $\Sigma_{\rm SFR}\approx500\,\msun\,{\rm yr^{-1}\,kpc^{-2}}$.
\rhz, with $\approx240\,\msun\,{\rm yr^{-1}\,kpc^{-2}}$, lies between the two classes, above GN-z9p4, GS-z9-0 and MoM-z14 (60--110$\,\msun\,{\rm yr^{-1}\,kpc^{-2}}$; \citealt{Schaerer2024A&A...687L..11S,Curti2025A&A...697A..89C,Naidu2026OJAp....956033N}), and it forms stars three to five times faster than any of them.
Its structure, a compact core with two-thirds of the light plus more diffuse light, resembles that of GN-z11, whose point source carries $\approx70\%$ of the F200W flux and which has a similar star formation rate ($\approx20\sfrunit$) and stellar mass ($10^{9.1}\msun$; \citealt{Tacchella2023ApJ...952...74T}) if all light from the point source is ascribed to star formation.

\subsection{Physical nature} \label{sec:nature}

An unobscured SFR of $\approx20$--$30\sfrunit$, with two-thirds of the UV light from a core $\approx0.1$\,kpc in radius, 570\,Myr after the Big Bang, places \rhz\ among the most intense star-forming systems known at this epoch.
Its compactness constrains how it forms stars.
A disk that kept the specific angular momentum of its dark matter halo would be several times larger: for a typical spin parameter of 0.035, the model of \citet{Mo1998MNRAS.295..319M} gives $r_e\approx0.6$\,kpc in a halo of $10^{11}\msun$ at $z=8.7$ and 1.4\,kpc in one of $10^{12}\msun$.
Its indicative stellar mass and the stellar-to-halo mass ratio found by abundance matching at $z\approx9$ \citep{Stefanon2021ApJ...922...29S}, converted to the same IMF, would place \rhz\ in a halo of $\sim5\times10^{11}\msun$, between these two cases.
The diffuse component of \rhz\ ($r_e\approx0.8$\,kpc) has about this size, but the core is 5--13 times smaller.
Most of the star formation therefore seems to take place in gas that has lost most of its angular momentum and flowed to the center, as in the wet compaction that turns gas-rich disks into compact, star-forming ``blue nuggets'' in simulations \citep{Dekel2014MNRAS.438.1870D,Zolotov2015MNRAS.450.2327Z}.
Mergers and counter-rotating streams can trigger such compaction, and the clump and the offset diffuse light of \rhz\ may be signs of such an event.
The feedback-free starburst model also predicts compact, efficient bursts, in halos above a mass that is $\approx8\times10^{10}\msun$ at $z=8.7$ and below the quenching mass of $\sim10^{12}\msun$, with half-mass radii of $\approx0.3$\,kpc at $z\approx10$ that are smaller in halos of low spin \citep{Dekel2023MNRAS.523.3201D,Li2024A&A...690A.108L}.
The halo estimated above for \rhz\ lies in this range.

Two further effects can make the UV light more compact than the stars.
In cosmological simulations, the intrinsic far-UV size-luminosity relation at $z\gtrsim5$ is flat or inverted, with the brightest galaxies the most compact, and it is dust concentrated in their centers that makes the observed sizes grow with luminosity \citep{Marshall2022MNRAS.511.5475M,Roper2022MNRAS.514.1921R}.
The blue UV slope of \rhz\ suggests that its center is not heavily attenuated, so that its observed size may be close to its intrinsic one.
In addition, galaxies at $z\geq4$ whose star formation is rising have smaller half-light radii, which \citet{Baker2026arXiv261041491B} attribute to central starbursts.
In that case \rhz\ may be a lower-mass galaxy caught near the peak of a burst \citep{Shen2023MNRAS.525.3254S,Sun2023ApJ...955L..35S,Gelli2024ApJ...975..192G}, which would give it strong Balmer and [\ion{O}{3}] lines and a rising star formation history.

The clump to the east, with 4\% of the UV light 2.2\,kpc from the core, may be a star-forming clump in an extended disk or a satellite being accreted.
Several of the most luminous galaxies at $z>8$ also have more than one component, including EGSY8p7 \citep{Ono2024PASJ...76..219O,Nakane2026ApJ..1011...21N} and the interacting system Gz9p3 \citep{Boyett2024NatAs...8..657B}.
Integral-field spectroscopy with higher spatial resolution can test whether the clump lies at the same redshift.

A compact core could also host an AGN.
The spectral slope of the source ($-2.3$) is indeed consistent with the slope of a standard accretion disk \citep[$-2.33$,][]{Shakura1973A&A....24..337S}.
A significant contribution from, or dominance by, an AGN has been proposed for other compact bright sources, such as GN-z11 \citep{Maiolino2024Natur.627...59M,Scholtz2024A&A...687A.283S,Ji2025MNRAS.541.2134J,Fabian2026MNRAS.547ag379F}, EGSY8p7 \citep{Larson2023ApJ...953L..29L} and GHZ2 \citep{Castellano2026OJAp....960281C}.
However, other works have disputed the presence of an AGN in these sources \citep{Alvarez-Marquez2025A&A...695A.250A,Zamora2025arXiv251209022Z}, or have suggested a varied contribution of AGN and star formation to the nuclear component \citep{CrespoGomez2026A&A...706A..46C,Koller2026arXiv261210943K, Nakane2026arXiv260812466N,Chen2026arXiv260812699C}.
An AGN component or central dust could cause the core to be redder than the extended light of \rhz\ (Section~\ref{sec:size}), although the observed color difference is only $2\sigma$.
\rhz\ is not detected in radio sky surveys, at 144\,MHz in LoTSS-DR3 \citep{Shimwell2026A&A...707A.198S}, where the rms at its position is 0.10\,mJy\,beam$^{-1}$ (6\arcsec\ beam), or at 3\,GHz in the four epochs of VLASS from 2017 to 2025 \citep{Lacy2020PASP..132c5001L}, where it is 0.12--0.14\,mJy\,beam$^{-1}$ in each and 0.065\,mJy\,beam$^{-1}$ when they are combined.
Most AGN are radio-quiet, however, so this does not rule one out.
If an AGN contributes to the UV light, the unobscured SFR, $\Sigma_{\rm SFR}$ and stellar mass given above are overestimated.
Photometry alone cannot distinguish an AGN from a central starburst.
Only spectroscopic follow-up observations of \rhz\ at rest-frame UV and optical wavelengths can, through the equivalent widths of nebular lines, emission-line diagnostic ratios, the N/O abundance, and any broad-line components \citep[e.g.,][]{Bunker2023A&A...677A..88B,Marques-Chaves2024A&A...681A..30M,Cai2026arXiv261219264C}, and integral-field spectroscopy can test whether the extended light contains line emission.

\subsection{Follow-up and outlook} \label{sec:followup}

At $m\approx25.3$, \rhz\ is bright enough for JWST/NIRSpec observations to measure its Lyman break, UV slope, and rest-frame UV+optical lines.
At $z\approx8.7$ these include [\ion{O}{3}]\,$\lambda5007$ near 4.9\,$\mu$m, which would give a precise redshift.
Photometry at 2--5\,$\mu$m would independently rule out a Balmer-break interloper and measure the stellar mass.
The source also lies in the field of the Roman program 1088 grism (1.6\,h) and prism (0.6\,h) exposures.
These are shallow and were taken without guiding, but they can be searched for any continuum break or bright UV lines once the calibration is refined after commissioning.

\rhz\ also previews the reach of Roman's surveys.
The data used here cover less than two WFI footprints, yet they already contain a galaxy at the brightest end of the $z\sim9$ luminosity function.
Scaling the predicted counts above to the $\sim2400$\,deg$^2$ of the High Latitude Wide Area Survey medium tier \citep{ObservationsTimeAllocationCommittee2025arXiv250510574O, TheHLISProjectInfrastructureTeam2026arXiv261217930T} gives $\sim3000$--$16000$ such galaxies at $8.5<z<9.5$, before selection losses.
That sample would measure the bright end of the luminosity function and its clustering with a precision far beyond what is possible today \citep{Waters2016MNRAS.463.3520W,Yung2023MNRAS.519.1578Y,Bagley2026arXiv260309828B}.

\section{Summary} \label{sec:summary}

We have presented \rhz, a compact, UV-luminous Lyman-break galaxy candidate at $z_{\rm phot}=8.68^{+0.50}_{-0.35}$ in the Roman PFAC deep field.
It is one of the first $z>8$ galaxy candidates reported from Roman.
\begin{enumerate}
\item The source is detected at $S/N=67$--138 in F129, F158 and F184, undetected in F087, and only tentatively detected in F106 (a break of $>2.4$\,mag at $2\sigma$).
It has $P(z>8)=0.95$, and the best low-redshift and brown-dwarf solutions are worse by $\Delta\chi^2=85$ and 177.
\item After the foreground neighbors are modeled, the total flux gives $\muv=-22.0\pm0.1$ and $\beta=-2.3\pm0.3$, implying an unobscured SFR of $\approx20$--$30\sfrunit$ and an indicative stellar mass of $\sim10^{9.2}\msun$.
If confirmed, \rhz\ would be among the three or four most UV-luminous galaxies known at $z>8$, comparable to EGSY8p7 and brighter than GN-z11.
\item The source is compact, with a half-light radius of $0.11^{+0.03}_{-0.05}$\,kpc, below every published size-luminosity relation at $z\gtrsim7$ and 4--10 times smaller than predicted by those measured at $z\approx7$--9.
Its light is best described by a marginally resolved core ($r_e\approx0.11$\,kpc) holding 64\% of the flux, a diffuse component offset by 0.4\,kpc that is detected in both epochs and in three filters, and a faint clump 2.2\,kpc to the east with 4\% of the flux and the colors of the rest of the galaxy.
The core is five to thirteen times smaller than a disk that retained the angular momentum of its halo, suggesting a central starburst driven by gas that has flowed inward, although an AGN could also contribute to the light of the core.
\item Its number density in the $\approx0.37$\,deg$^2$ searched, $\phi=4.0^{+9.2}_{-3.3}\times10^{-7}$\,Mpc$^{-3}$\,mag$^{-1}$, agrees with the bright end of the $z\sim9$ UV luminosity function, which predicts 0.5--2.5 such galaxies in our volume.
\end{enumerate}
Spectroscopic confirmation with JWST is the next step to explore its nature and physical properties.
Roman's full planned surveys should find thousands of galaxies like \rhz, turning today's handful into a large statistical sample.

\begin{acknowledgments}
RM acknowledges support from the Science and Technology Facilities Council (STFC), the European Research Council (ERC) through Advanced Grant 695671 ``QUENCH'', and the UK Research and Innovation (UKRI) Frontier Research grant RISEandFALL.
RM also acknowledges support from a Royal Society Research Professorship grant. 
ZC acknowledges support from the National Key R\&D Program of China (grant No. 2023YFA1605600), National Natural Science Foundation of China (\#12525303), Tsinghua University Initiative Scientific Research Program, and New Cornerstone Science Foundation through the XPLORER PRIZE.
IJ acknowledges the support of the Gruber Foundation through the Gruber fellowship.
RGP acknowledges support by the Science and Technology Facilities Council (STFC), by the ERC through Advanced Grant 695671 ``QUENCH'', and by the UKRI Frontier Research grant RISEandFALL.
UT acknowledges support from a PhD studentship awarded by the University of Cambridge, UK Science and Technology Facilities Council (STFC).

This work is based on observations made with the NASA Nancy Grace Roman Space Telescope. The data were obtained from the Mikulski Archive for Space Telescopes at the Space Telescope Science Institute, which is operated by the Association of Universities for Research in Astronomy, Inc., under NASA contract NAS5-26555 for Roman.  These observations are associated with the CAR-917: PFAC Deep Field, PID 1084, and CAR-919: Dithered Grism Opportunity CAR, PID 1088.
This research made use of services provided by the Roman Research Nexus, a cloud-based science platform maintained and operated by the Space Telescope Science Institute (STScI). STScI is operated by the Association of Universities for Research in Astronomy (AURA), Inc., under contract with the U.S. National Aeronautics and Space Administration (NASA).
Generative AI (Anthropic Claude) assisted with draft language editing, coding, and literature searching. The authors reviewed and approved all scientific content, interpretations, references, and final wording and take full responsibility for the manuscript.
\end{acknowledgments}

\facilities{Roman (WFI)}

\software{astropy \citep{AstropyCollaboration2013A&A...558A..33A,AstropyCollaboration2018AJ....156..123A,AstropyCollaboration2022ApJ...935..167A},
chita (Appendix~\ref{app:chita}, Li et al. in prep.),
matplotlib \citep{Hunter2007CSE.....9...90H},
NumPy \citep{Harris2020Natur.585..357H},
romancal,
SciPy \citep{Virtanen2020NaMet..17..261V}.}

\appendix

\section{The \texttt{chita} package} \label{app:chita}

This paper uses \texttt{chita}, a package we are developing to search large multi-band images for sources such as high-redshift galaxies.
Such searches usually chain several programs, for example \textsc{SExtractor} \citep{Bertin1996A&AS..117..393B} for detection and photometry, separate codes to model and match the PSFs, and EAZY \citep{Brammer2008ApJ...686.1503B} for photometric redshifts.
Each program has its own configuration and file formats, and the slowest one sets how quickly a survey can be reprocessed as new data arrive.
\texttt{chita} covers all of these steps in one package, from the reduced images to a list of candidates with figures for inspection.
It is designed for images resampled and stacked from many dithered exposures, such as the Roman skycells, where pixel noise is correlated and depth and PSF vary across the field.
Its core is written in \texttt{Rust} and runs every stage in parallel, and it is driven from Python or the command line.
The name \texttt{chita} is pronounced like ``cheetah'', and it can be installed with \texttt{pip install chita} using Python 3.9 or newer.
The design of the package, algorithms, and their tests will be described in a separate paper (M.~Li et al., in preparation).
Here we summarize the parts used in this work (version 0.0.3).

\paragraph{Detection}
\texttt{chita} filters each image with a Gaussian matched to its PSF and divides it by the noise of the filtered map as measured on empty sky, not by the value expected for uncorrelated pixels.
Its thresholds are therefore true significances, also on resampled and stacked images such as the Roman skycells, whose pixel noise is correlated.
For several bands on one pixel grid, it takes the best normalized sum of the significance maps at each pixel over contiguous runs of bands in wavelength order.
It converts that sum back to an equivalent single-band significance, with its distribution in pure noise, including the measured correlation between bands.
A source seen only in part of the bands, such as a dropout or a line emitter, is thus not diluted by the other bands in which it is absent.
Sources are those peaks above $5\sigma$ within footprints above $2\sigma$.
Blended footprints are split with a component tree whose branches must be significant in units of the noise, and the remaining pixels are assigned by a watershed.
A pyramid of coarser significance maps adds diffuse sources, and the same detection run on the inverted image estimates the number of spurious ones.

\paragraph{Photometry}
Every band is measured in the apertures of the detection: circles of radius 0\farcs10--0\farcs50 and Kron ellipses, with the pixels of neighboring sources replaced by their mirror image across the source.
\texttt{chita} builds the ePSFs from the stars in each image and the kernels that match them to a reference PSF, and it corrects aperture fluxes to total fluxes with the ePSF of each band.
Flux errors are scaled to the noise measured in random apertures on empty sky, which includes the correlation between pixels.

\paragraph{Photometric redshifts}
At every redshift of a grid with steps of 0.002 in $\ln(1+z)$ up to $z=20$, \texttt{chita} fits the fluxes with a non-negative combination of templates, following the conventions and input files of EAZY \citep{Brammer2008ApJ...686.1503B}.
The fit is as exact as EAZY's.
On EAZY's own inputs, it reproduces EAZY's $\chi^2(z)$ to $10^{-7}$, about ten times faster per core.
For Roman we used the WFI throughputs distributed with EAZY.

\paragraph{Inspection}
For every candidate, \texttt{chita} draws a figure with the SED, $p(z)$ and $\chi^2(z)$, stamps in every band, the detection image and a color composite.
Figures~\ref{fig:images} and \ref{fig:sed} follow its design and layout.

\bibliography{main}{}

@ARTICLE{TheHLISProjectInfrastructureTeam2026arXiv261217930T,
       author = {{The HLIS Project Infrastructure Team} and {Anbajagane}, Dhayaa and {Andrews}, Brett H. and {Bagley}, Micaela B. and {Bechtol}, Keith and {Benecchi}, Susan D. and {Berlfein}, Federico and {Blanton}, Michael R. and {Blazek}, Jonathan and {Bowden}, Haley and {Cao}, Kaili and {Chang}, Chihway and {Chaurasiya}, Navin and {Chen}, Kai-Feng and {Choi}, Ami and {Dalal}, Nihar and {De Rosa}, Gisella and {Dor{\'e}}, Olivier and {Durbin}, Meredith and {Eifler}, Tim and {Fang}, Yuedong and {Gabe}, Michael and {Gomes}, Rafael C.~H. and {Guinot}, Axel and {Harbo Torres}, Anthony and {Hickox}, Ryan C. and {Hirata}, Christopher M. and {Huang}, Yu-Hsiu and {HyeongHan}, Kim and {Jarvis}, Mike and {Kannawadi}, Arun and {Krause}, Elisabeth and {Kruk}, Jeffrey W. and {Lajoie}, Charles-Philippe and {Laliotis}, Katherine and {von der Linden}, Anja and {Macbeth}, Emily and {Mandelbaum}, Rachel and {Markovi{\v{c}}}, Katarina and {Masters}, Daniel C. and {Mau}, Sidney and {McEnery}, Julie E. and {Meehan}, Clare and {Miranda}, Vivian and {Miyatake}, Hironao and {Moore}, Elise and {Mpetha}, Charlie T. and {Newman}, Jeffrey A. and {Padmanabhan}, Nikhil and {Paine}, Jennie and {Pike}, Rosemary E. and {Rebou{\c{c}}as}, Jo{\~a}o and {Robertson}, Brant and {Pranjal}, R.~S. and {Salcedo}, Andr{\'e}s N. and {Salcedo Hernandez}, Yoquelbin and {S{\'a}nchez}, Javier and {Sanderson}, Robyn E. and {{\v{S}}ar{\v{c}}evi{\'c}}, Nikolina and {Sattari}, Zahra and {Schlafly}, Edward F. and {Shin}, Tae-hyeon and {Scognamiglio}, Diana and {de Souza}, Diogo H.~F. and {Teixeira}, Raul and {Tereno}, Ismael and {Thob}, Adrien C.~R. and {To}, Chun-Hao and {Troxel}, M.~A. and {van der Wild}, Matthijs and {Wechsler}, Risa H. and {Weinberg}, David H. and {Wells}, Brenna and {Williams}, Benjamin F. and {Xu}, Jiachuan and {Yamamoto}, Masaya and {Yin}, Boyan and {Yung}, L.~Y. Aaron and {Zhang}, Junzhou and {Zhang}, Tianqing and {Zhao}, Yifan Megan and {Zhen}, Yufei},
        title = "{The High-Latitude Wide-Area Imaging Survey of the Nancy Grace Roman Space Telescope}",
      journal = {arXiv},
         year = 2026,
        month = dec,
          eid = {arXiv:2612.17930},
        pages = {arXiv:2612.17930},
          doi = {10.48550/arXiv.2612.17930},
archivePrefix = {arXiv},
       eprint = {2612.17930},
 primaryClass = {astro-ph.IM},
       adsurl = {https://scixplorer.org/abs/2026arXiv261217930T}
}

@ARTICLE{Cai2026arXiv261219264C,
       author = {{Cai}, Sijia and {Cai}, Zheng and {Lin}, Xiaojing and {Zhu}, Yongda and {Sun}, Fengwu and {Egami}, Eiichi and {Fan}, Xiaohui and {Bian}, Fuyan and {Bunker}, Andrew J. and {Hainline}, Kevin and {Ikeda}, Ryota and {Li}, Mingyu and {Lyu}, Jianwei and {Maiolino}, Roberto and {Nakajima}, Kimihiko and {Robertson}, Brant and {Wang}, Xiaohan and {Wu}, Yunjing and {Zhang}, Junyu},
        title = "{DIVER: Nitrogen Enrichment and High-density Ionized Gas across Galaxies, AGNs and LRDs}",
      journal = {arXiv},
         year = 2026,
        month = dec,
          eid = {arXiv:2612.19264},
        pages = {arXiv:2612.19264},
archivePrefix = {arXiv},
       eprint = {2612.19264},
 primaryClass = {astro-ph.GA},
       adsurl = {https://scixplorer.org/abs/2026arXiv261219264C}
}

@ARTICLE{Akins2026arXiv261206395A,
       author = {{Akins}, Hollis B. and {Casey}, Caitlin M. and {Franco}, Maximilien and {Finkelstein}, Steven L. and {Boylan-Kolchin}, Michael and {Carl}, Naomi and {Conselice}, Christopher J. and {Dayal}, Pratika and {Faisst}, Andreas L. and {Fujimoto}, Seiji and {Hirschmann}, Michaela and {Inayoshi}, Kohei and {Koekemoer}, Anton M. and {Lu}, Ting-Yi and {Maraston}, Claudia and {Martin}, Crystal L. and {Mobasher}, Bahram and {Mu{\~n}oz}, Julian B. and {Rich}, R. Michael and {Robertson}, Brant E. and {Scarlata}, Claudia and {Serjeant}, Stephen and {Urbano Stawinski}, Stephanie M. and {Walter}, Fabian and {Zavala}, Jorge A.},
        title = "{ZENITH: Spectroscopic confirmation of a UV-luminous galaxy at $z \approx 13.47$ in the COSMOS field}",
      journal = {arXiv},
         year = 2026,
        month = dec,
          eid = {arXiv:2612.06395},
        pages = {arXiv:2612.06395},
          doi = {10.48550/arXiv.2612.06395},
archivePrefix = {arXiv},
       eprint = {2612.06395},
 primaryClass = {astro-ph.GA},
       adsurl = {https://scixplorer.org/abs/2026arXiv261206395A}
}

@ARTICLE{Shakura1973A&A....24..337S,
       author = {{Shakura}, N.~I. and {Sunyaev}, R.~A.},
        title = "{Black holes in binary systems. Observational appearance.}",
      journal = {A\&A},
         year = 1973,
        month = jan,
       volume = {24},
        pages = {337-355},
       adsurl = {https://scixplorer.org/abs/1973A&A....24..337S}
}

@ARTICLE{Koller2026arXiv261210943K,
       author = {{Koller}, Maria and {Maiolino}, Roberto and {Isobe}, Yuki and {D'Eugenio}, Francesco and {{\"U}bler}, Hannah and {Li}, Mingyu and {Perna}, Michele and {Ji}, Xihan and {Scholtz}, Jan and {Bunker}, Andrew J. and {Cresci}, Giovanni and {Curti}, Mirko and {Marconi}, Alessandro and {Thakurdesai}, Urvi and {Zamora}, Sandra},
        title = "{Nitrogen at the Heart: Extreme Multi-Density Structure and Steep Abundance Gradients at z=10.6 in GN-z11}",
      journal = {arXiv},
         year = 2026,
        month = dec,
          eid = {arXiv:2612.10943},
        pages = {arXiv:2612.10943},
archivePrefix = {arXiv},
       eprint = {2612.10943},
 primaryClass = {astro-ph.GA},
       adsurl = {https://scixplorer.org/abs/2026arXiv261210943K}
}

@ARTICLE{Nakane2026arXiv260812466N,
       author = {{Nakane}, Minami and {Ouchi}, Masami},
        title = "{Why is GN-z11 Bright, Compact, and Nitrogen Enhanced? Insights from UV Absorption and Emission Diagnostics}",
      journal = {arXiv},
         year = 2026,
        month = aug,
          eid = {arXiv:2608.12466},
        pages = {arXiv:2608.12466},
          doi = {10.48550/arXiv.2608.12466},
archivePrefix = {arXiv},
       eprint = {2608.12466},
 primaryClass = {astro-ph.GA},
       adsurl = {https://scixplorer.org/abs/2026arXiv260812466N}
}

@ARTICLE{Chen2026arXiv260812699C,
       author = {{Chen}, Zuyi and {Stark}, Daniel P. and {Mason}, Charlotte A. and {Senchyna}, Peter and {Tang}, Mengtao and {Keerthi Vasan G.}, C. and {Whitler}, Lily and {Plat}, Adele and {Gelli}, Viola},
        title = "{SPURS: Massive Stars, Dense Gas, and Ly$α$ Escape in GN-z11 at $z = 10.6$}",
      journal = {arXiv},
         year = 2026,
        month = aug,
          eid = {arXiv:2608.12699},
        pages = {arXiv:2608.12699},
          doi = {10.48550/arXiv.2608.12699},
archivePrefix = {arXiv},
       eprint = {2608.12699},
 primaryClass = {astro-ph.GA},
       adsurl = {https://scixplorer.org/abs/2026arXiv260812699C}
}

@ARTICLE{Fabian2026MNRAS.547ag379F,
       author = {{Fabian}, A.~C. and {Jiang}, J. and {Baker}, W.~M. and {Maiolino}, R. and {Ji}, X. and {Juod{\v{z}}balis}, I. and {Scholtz}, J.},
        title = "{The possible accretion discs of GN-z11 at redshift z = 10.6, MoM-z14 at z = 14.44, and other high-redshift objects}",
      journal = {MNRAS},
         year = 2026,
        month = apr,
       volume = {547},
       number = {3},
          eid = {stag379},
        pages = {stag379},
          doi = {10.1093/mnras/stag379},
archivePrefix = {arXiv},
       eprint = {2509.05459},
 primaryClass = {astro-ph.GA},
       adsurl = {https://scixplorer.org/abs/2026MNRAS.547ag379F}
}

@ARTICLE{CrespoGomez2026A&A...706A..46C,
       author = {{Crespo G{\'o}mez}, A. and {Colina}, L. and {P{\'e}rez-Gonz{\'a}lez}, P.~G. and {{\'A}lvarez-M{\'a}rquez}, J. and {Garc{\'\i}a-Mar{\'\i}n}, M. and {Alonso-Herrero}, A. and {Annunziatella}, M. and {Bik}, A. and {Bosman}, S. and {Bunker}, A.~J. and {Labiano}, A. and {Langeroodi}, D. and {Rinaldi}, P. and {{\"O}stlin}, G. and {Boogaard}, L. and {Gillman}, S. and {Barro}, G. and {Finkelstein}, S.~L. and {Leung}, G.~C.~K.},
        title = "{MIRI spectrophotometry of GN-z11: Detection and nature of an optical red continuum component}",
      journal = {A\&A},
         year = 2026,
        month = jan,
       volume = {706},
          eid = {A46},
        pages = {A46},
          doi = {10.1051/0004-6361/202556814},
archivePrefix = {arXiv},
       eprint = {2512.02997},
 primaryClass = {astro-ph.GA},
       adsurl = {https://scixplorer.org/abs/2026A&A...706A..46C}
}

@ARTICLE{Ji2025MNRAS.541.2134J,
       author = {{Ji}, Xihan and {Maiolino}, Roberto and {Ferland}, Gary and {D'Eugenio}, Francesco and {Bhatawdekar}, Rachana and {Charlot}, St{\'e}phane and {Chevallard}, Jacopo and {Curti}, Mirko and {Curtis-Lake}, Emma and {Hainline}, Kevin and {Ji}, Zhiyuan and {Robertson}, Brant and {Rodr{\'\i}guez Del Pino}, Bruno and {Scholtz}, Jan and {Tacchella}, Sandro and {Williams}, Christina C. and {Witstok}, Joris},
        title = "{JADES ─ the small blue bump in GN-z11: insights into the nuclear region of a galaxy at z = 10.6}",
      journal = {MNRAS},
         year = 2025,
        month = aug,
       volume = {541},
       number = {3},
        pages = {2134-2161},
          doi = {10.1093/mnras/staf1083},
archivePrefix = {arXiv},
       eprint = {2405.05772},
 primaryClass = {astro-ph.GA},
       adsurl = {https://scixplorer.org/abs/2025MNRAS.541.2134J}
}

@ARTICLE{Scholtz2024A&A...687A.283S,
       author = {{Scholtz}, Jan and {Witten}, Callum and {Laporte}, Nicolas and {{\"U}bler}, Hannah and {Perna}, Michele and {Maiolino}, Roberto and {Arribas}, Santiago and {Baker}, William M. and {Bennett}, Jake S. and {D'Eugenio}, Francesco and {Simmonds}, Charlotte and {Tacchella}, Sandro and {Witstok}, Joris and {Bunker}, Andrew J. and {Carniani}, Stefano and {Charlot}, St{\'e}phane and {Cresci}, Giovanni and {Curtis-Lake}, Emma and {Eisenstein}, Daniel J. and {Kumari}, Nimisha and {Robertson}, Brant and {Rodr{\'\i}guez Del Pino}, Bruno and {Smit}, Renske and {Venturi}, Giacomo and {Williams}, Christina C. and {Willmer}, Christopher N.~A.},
        title = "{GN-z11: The environment of an active galactic nucleus at z = 10.603. New insights into the most distant Ly{\ensuremath{\alpha}} detection}",
      journal = {A\&A},
         year = 2024,
        month = jul,
       volume = {687},
          eid = {A283},
        pages = {A283},
          doi = {10.1051/0004-6361/202347187},
archivePrefix = {arXiv},
       eprint = {2306.09142},
 primaryClass = {astro-ph.GA},
       adsurl = {https://scixplorer.org/abs/2024A&A...687A.283S}
}

@ARTICLE{Castellano2026OJAp....960281C,
       author = {{Castellano}, M. and {Napolitano}, L. and {Moreschini}, B. and {Calabr{\`o}}, A. and {Christensen}, L. and {Llerena}, M. and {Bakx}, T.~J.~L.~C. and {Belfiore}, F. and {Bevacqua}, D. and {Dickinson}, M. and {Fontana}, A. and {Gandolfi}, G. and {Gasparetto}, T. and {Marconi}, A. and {Mascia}, S. and {Merlin}, E. and {Morishita}, T. and {Nanayakkara}, T. and {Paris}, D. and {Pentericci}, L. and {P{\'e}rez-D{\'\i}az}, B. and {Roberts-Borsani}, G. and {Ruiz}, S. Rojas and {Santini}, P. and {Treu}, T. and {Vanzella}, E. and {Vulcani}, B. and {Wang}, X. and {Yoon}, I. and {Zavala}, J.},
        title = "{Investigating ionising sources and the complex interstellar medium of GHZ2 at z = 12.3}",
      journal = {OJAp},
         year = 2026,
        month = apr,
       volume = {9},
        pages = {60281},
          doi = {10.33232/001c.160281},
archivePrefix = {arXiv},
       eprint = {2512.08490},
 primaryClass = {astro-ph.GA},
       adsurl = {https://scixplorer.org/abs/2026OJAp....960281C}
}

@ARTICLE{Donnan2026arXiv261012322D,
       author = {{Donnan}, Callum T. and {Dickinson}, Mark and {Napolitano}, Lorenzo and {Arrabal Haro}, Pablo and {Taylor}, Anthony J. and {Akins}, Hollis B. and {Begley}, Ryan and {Bevacqua}, Davide and {Carnall}, Adam C. and {Castellano}, Marco and {Cullen}, Fergus and {Dunlop}, James S. and {Finkelstein}, Steven L. and {Flayhart}, Carter and {Giavalisco}, Mauro and {Hirschmann}, Michaela and {Lucas}, Ray A. and {McLeod}, Derek J. and {McLure}, Ross J. and {Papovich}, Casey and {Pentericci}, Laura and {P{\'e}rez-D{\'\i}az}, Borja and {Stanton}, Thomas M. and {Yung}, L.~Y. Aaron},
        title = "{JWST CAPERS: Spectroscopic evaluation of very high redshift galaxy candidates}",
      journal = {arXiv},
         year = 2026,
        month = oct,
          eid = {arXiv:2610.12322},
        pages = {arXiv:2610.12322},
          doi = {10.48550/arXiv.2610.12322},
archivePrefix = {arXiv},
       eprint = {2610.12322},
 primaryClass = {astro-ph.GA},
       adsurl = {https://scixplorer.org/abs/2026arXiv261012322D}
}

@ARTICLE{Fontana2026arXiv261012121F,
       author = {{Fontana}, A. and {Atek}, H. and {Bromm}, V. and {Bunker}, A.~J. and {Castellano}, M. and {Dayal}, P. and {D'Eugenio}, F. and {Elbaz}, D. and {Ferrara}, A. and {Finkelstein}, S.~L. and {Fujimoto}, S. and {Giavalisco}, M. and {Harikane}, Y. and {Kobayashi}, C. and {Pacucci}, F. and {P{\'e}rez-Gonz{\'a}lez}, P.~G. and {Rosati}, P. and {Trinca}, A. and {Tripodi}, R. and {Santini}, P. and {Vanzella}, E. and {Venditti}, A. and {Weibel}, A.},
        title = "{Too many or too bright? Status and perspectives in the study of the UV Luminosity Function at z>10}",
      journal = {arXiv},
         year = 2026,
        month = oct,
          eid = {arXiv:2610.12121},
        pages = {arXiv:2610.12121},
          doi = {10.48550/arXiv.2610.12121},
archivePrefix = {arXiv},
       eprint = {2610.12121},
 primaryClass = {astro-ph.GA},
       adsurl = {https://scixplorer.org/abs/2026arXiv261012121F}
}

@ARTICLE{Roberts-Borsani2026MNRAS.548ag701R,
       author = {{Roberts-Borsani}, Guido and {Oesch}, Pascal A. and {Ellis}, Richard and {Weibel}, Andrea and {Giovinazzo}, Emma and {Bouwens}, Rychard and {Dayal}, Pratika and {Fontana}, Adriano and {Heintz}, Kasper E. and {Matthee}, Jorryt and {Meyer}, Romain A. and {Pentericci}, Laura and {Shapley}, Alice and {Tacchella}, Sandro and {Treu}, Tommaso and {Walter}, Fabian and {Atek}, Hakim and {Bose}, Sownak and {Castellano}, Marco and {Fudamoto}, Yoshinobu and {Morishita}, Takahiro and {Naidu}, Rohan P. and {Sanders}, Ryan L. and {van der Wel}, Arjen},
        title = "{JWST spectroscopic insights into the diversity of galaxies in the first 500 Myr: short-lived snapshots along a common evolutionary pathway}",
      journal = {MNRAS},
         year = 2026,
        month = may,
       volume = {548},
       number = {3},
          eid = {stag701},
        pages = {stag701},
          doi = {10.1093/mnras/stag701},
archivePrefix = {arXiv},
       eprint = {2508.21708},
 primaryClass = {astro-ph.GA},
       adsurl = {https://scixplorer.org/abs/2026MNRAS.548ag701R}
}

@ARTICLE{Donnan2026ApJ..1002..134D,
       author = {{Donnan}, Callum T. and {McLeod}, Derek J. and {McLure}, Ross J. and {Dunlop}, James S. and {Cullen}, Fergus and {Dickinson}, Mark and {Arrabal Haro}, Pablo and {Taylor}, Anthony J. and {Bondestam}, Cecilia and {Liu}, Feng-Yuan and {Arellano-C{\'o}rdova}, Karla Z. and {Barrufet}, Laia and {Begley}, Ryan and {Carnall}, Adam C. and {Golawska}, Hanna and {Leung}, Ho-Hin and {Scholte}, Dirk and {Stanton}, Thomas M.},
        title = "{Spectroscopic Confirmation of a Large and Luminous Galaxy with Weak Emission Lines at z = 13.53}",
      journal = {ApJ},
         year = 2026,
        month = may,
       volume = {1002},
       number = {2},
          eid = {134},
        pages = {134},
          doi = {10.3847/1538-4357/ae5c05},
archivePrefix = {arXiv},
       eprint = {2601.11515},
 primaryClass = {astro-ph.GA},
       adsurl = {https://scixplorer.org/abs/2026ApJ..1002..134D}
}

@ARTICLE{Munoz2026MNRAS.547ag415M,
       author = {{Mu{\~n}oz}, Julian B. and {Chisholm}, John and {Sun}, Guochao and {Samuel}, Jenna and {Mirocha}, Jordan and {Bregou}, Emily and {Venditti}, Alessandra and {Qezlou}, Mahdi and {Simmonds}, Charlotte and {Endsley}, Ryan},
        title = "{Relatively fast and reasonably furious: evidence for increased burstiness in smaller haloes at cosmic dawn}",
      journal = {MNRAS},
         year = 2026,
        month = apr,
       volume = {547},
       number = {4},
          eid = {stag415},
        pages = {stag415},
          doi = {10.1093/mnras/stag415},
archivePrefix = {arXiv},
       eprint = {2601.07912},
 primaryClass = {astro-ph.GA},
       adsurl = {https://scixplorer.org/abs/2026MNRAS.547ag415M}
}

@ARTICLE{Tang2026ApJ..1001...38T,
       author = {{Tang}, Mengtao and {Stark}, Daniel P. and {Mason}, Charlotte A. and {Gelli}, Viola and {Chen}, Zuyi and {Topping}, Michael W.},
        title = "{The JWST Spectroscopic Properties of Galaxies at z = 9{\ensuremath{-}}14}",
      journal = {ApJ},
         year = 2026,
        month = apr,
       volume = {1001},
       number = {1},
          eid = {38},
        pages = {38},
          doi = {10.3847/1538-4357/ae4edb},
archivePrefix = {arXiv},
       eprint = {2507.08245},
 primaryClass = {astro-ph.GA},
       adsurl = {https://scixplorer.org/abs/2026ApJ..1001...38T}
}

@ARTICLE{Rojas-Ruiz2026ApJ..1000..285R,
       author = {{Rojas-Ruiz}, Sof{\'\i}a and {Roberts-Borsani}, Guido and {Morishita}, Takahiro and {Calabr{\`o}}, Antonello and {Bagley}, Micaela and {Treu}, Tommaso and {Finkelstein}, Steven L. and {Stiavelli}, Massimo and {Trenti}, Michele and {Yung}, L.~Y. Aaron},
        title = "{The BoRG-JWST Survey: Analogs at z {\ensuremath{\sim}} 8 to the UV-luminous Galaxy Population at z {\ensuremath{\gtrsim}} 10}",
      journal = {ApJ},
         year = 2026,
        month = apr,
       volume = {1000},
       number = {2},
          eid = {285},
        pages = {285},
          doi = {10.3847/1538-4357/ae4f65},
archivePrefix = {arXiv},
       eprint = {2507.01014},
 primaryClass = {astro-ph.GA},
       adsurl = {https://scixplorer.org/abs/2026ApJ..1000..285R}
}

@ARTICLE{Bagley2026arXiv260309828B,
       author = {{Bagley}, Micaela B. and {Finkelstein}, Steven L. and {Rhoads}, James and {Malhotra}, Sangeeta and {Yung}, L.~Y. Aaron and {Somerville}, Rachel S. and {Papovich}, Casey},
        title = "{Going Wide and Deep with Roman: The z\raisebox{-0.5ex}\textasciitilde6-9 UV luminosity function in a Roman Deep Field}",
      journal = {arXiv},
         year = 2026,
        month = mar,
          eid = {arXiv:2603.09828},
        pages = {arXiv:2603.09828},
          doi = {10.48550/arXiv.2603.09828},
archivePrefix = {arXiv},
       eprint = {2603.09828},
 primaryClass = {astro-ph.GA},
       adsurl = {https://scixplorer.org/abs/2026arXiv260309828B}
}

@ARTICLE{Naidu2026OJAp....956033N,
       author = {{Naidu}, Rohan P. and {Oesch}, Pascal A. and {Brammer}, Gabriel and {Weibel}, Andrea and {Li}, Yijia and {Matthee}, Jorryt and {Chisolm}, John and {Pollock}, Clara L. and {Heintz}, Kasper E. and {Johnson}, Benjamin D. and {Shen}, Xuejian and {Hviding}, Raphael E. and {Leja}, Joel and {Tacchella}, Sandro and {Ganguly}, Arpita and {Witten}, Callum and {Atek}, Hakim and {Belli}, Siro and {Bose}, Sownak and {Bouwens}, Rychard and {Dayal}, Pratika and {Decarli}, Roberto and {de Graaff}, Anna and {Fudamoto}, Yoshinobu and {Giovinazzo}, Emma and {Greene}, Jenny E. and {Illingworth}, Garth and {Inoue}, Akio K. and {Kane}, Sarah G. and {Labbe}, Ivo and {Leonova}, Ecaterina and {Marques-Chaves}, Rui and {Meyer}, Roman A. and {Nelson}, Erica J. and {Roberts-Borsani}, Guido and {Schaerer}, Daniel and {Simcoe}, Robert A. and {Stefanon}, Mauro and {Sugahara}, Yuma and {Toft}, Sune and {van der Wel}, Arjen and {van Dokkum}, Pieter and {Walter}, Fabian and {Watson}, Darrach and {Weaver}, John R. and {Whitaker}, Katherine E.},
        title = "{A Cosmic Miracle: A Remarkably Luminous Galaxy at zspec = 14.44 Confirmed with JWST}",
      journal = {OJAp},
         year = 2026,
        month = jan,
       volume = {9},
        pages = {56033},
          doi = {10.33232/001c.156033},
archivePrefix = {arXiv},
       eprint = {2505.11263},
 primaryClass = {astro-ph.GA},
       adsurl = {https://scixplorer.org/abs/2026OJAp....956033N}
}

@ARTICLE{Zamora2025arXiv251209022Z,
       author = {{Zamora}, Sandra and {Carniani}, Stefano and {Bertola}, Elena and {Parlanti}, Eleonora and {P{\'e}rez-Gonz{\'a}lez}, Pablo G. and {Arribas}, Santiago and {B{\"o}ker}, Torsten and {Bunker}, Andrew J. and {D'Eugenio}, Francesco and {Maiolino}, Roberto and {Perna}, Michele and {Rodr{\'\i}guez Del Pino}, Bruno and {{\"U}bler}, Hannah and {Cresci}, Giovanni and {Jones}, Gareth C. and {Lamperti}, Isabella and {Scholtz}, Jan and {Trefoloni}, Bartolomeo and {Venturi}, Giacomo},
        title = "{GA-NIFS: Understanding the ionization nature of EGSY8p7/CEERS-1019. Evidence for a star formation-driven outflow at z = 8.6}",
      journal = {arXiv},
         year = 2025,
        month = dec,
          eid = {arXiv:2512.09022},
        pages = {arXiv:2512.09022},
          doi = {10.48550/arXiv.2512.09022},
archivePrefix = {arXiv},
       eprint = {2512.09022},
 primaryClass = {astro-ph.GA},
       adsurl = {https://scixplorer.org/abs/2025arXiv251209022Z}
}

@ARTICLE{Donnan2025ApJ...993..224D,
       author = {{Donnan}, Callum T. and {Dickinson}, Mark and {Taylor}, Anthony J. and {Arrabal Haro}, Pablo and {Finkelstein}, Steven L. and {Stanton}, Thomas M. and {Jung}, Intae and {Papovich}, Casey and {Akins}, Hollis B. and {Koekemoer}, Anton M. and {McLeod}, Derek J. and {Napolitano}, Lorenzo and {Amor{\'\i}n}, Ricardo O. and {Begley}, Ryan and {Burgarella}, Denis and {Carnall}, Adam C. and {Casey}, Caitlin M. and {Calabr{\`o}}, Antonello and {Cullen}, Fergus and {Dunlop}, James S. and {Ellis}, Richard S. and {Fern{\'a}ndez}, Vital and {Giavalisco}, Mauro and {Hirschmann}, Michaela and {Hu}, Weida and {Illingworth}, Garth and {Kartaltepe}, Jeyhan S. and {Kocevski}, Dale D. and {Kokorev}, Vasily and {Leung}, Ho-Hin and {Lucas}, Ray A. and {Morales}, Alexa M. and {McLure}, Ross and {Pentericci}, Laura and {P{\'e}rez-Gonz{\'a}lez}, Pablo G. and {Somerville}, Rachel S. and {Stevenson}, Struan and {Trump}, Jonathan R. and {Yung}, L.~Y. Aaron and {Zavala}, Jorge A.},
        title = "{Very Bright, Very Blue, and Very Red: JWST CAPERS Analysis of Highly Luminous Galaxies with Extreme Ultraviolet Slopes at z = 10}",
      journal = {ApJ},
         year = 2025,
        month = nov,
       volume = {993},
       number = {2},
          eid = {224},
        pages = {224},
          doi = {10.3847/1538-4357/ae0a1f},
archivePrefix = {arXiv},
       eprint = {2507.10518},
 primaryClass = {astro-ph.GA},
       adsurl = {https://scixplorer.org/abs/2025ApJ...993..224D}
}

@ARTICLE{Ono2025ApJ...991..222O,
       author = {{Ono}, Yoshiaki and {Ouchi}, Masami and {Harikane}, Yuichi and {Yajima}, Hidenobu and {Nakajima}, Kimihiko and {Fujimoto}, Seiji and {Nakane}, Minami and {Xu}, Yi},
        title = "{Morphological Demographics of Galaxies at z {\ensuremath{\sim}} 10─16: Log-normal Size Distribution and Exponential Profiles Consistent with the Disk Formation Scenario}",
      journal = {ApJ},
         year = 2025,
        month = oct,
       volume = {991},
       number = {2},
          eid = {222},
        pages = {222},
          doi = {10.3847/1538-4357/adfc4d},
archivePrefix = {arXiv},
       eprint = {2502.08885},
 primaryClass = {astro-ph.GA},
       adsurl = {https://scixplorer.org/abs/2025ApJ...991..222O}
}

@ARTICLE{Franco2025arXiv250804791F,
       author = {{Franco}, Maximilien and {Casey}, Caitlin M. and {Akins}, Hollis B. and {Ilbert}, Olivier and {Shuntov}, Marko and {Finkelstein}, Steven L. and {Paquereau}, Louise and {Faisst}, Andreas L. and {Koekemoer}, Anton M. and {Hirschmann}, Michaela and {Cantarella}, Sebastiano and {Drakos}, Nicole E. and {Wilkins}, Stephen M. and {McCracken}, Henry Joy and {Kartaltepe}, Jeyhan S. and {Maraston}, Claudia and {Abedini}, Fatemeh and {Achenbach}, Mark J. and {Arango-Toro}, Rafael C. and {Gentile}, Fabrizio and {Gozaliasl}, Ghassem and {Inayoshi}, Kohei and {Kakkad}, Darshan and {Kalantari}, Atousa and {Khostovan}, Ali Ahmad and {Kokorev}, Vasily and {Lambrides}, Erini and {Leroy}, Gavin and {Massey}, Richard and {Mobasher}, Bahram and {Newman}, Sophie L. and {Rhodes}, Jason and {Rich}, R. Michael and {Robertson}, Brant E. and {Sanders}, David B. and {Tanaka}, Takumi S. and {Vijayan}, Aswin P. and {Weaver}, John R. and {Yang}, Lilan and {Yu}, Si-Yue},
        title = "{Physical properties of galaxies and the UV Luminosity Function from $z\sim6$ to $z\sim14$ in COSMOS-Web}",
      journal = {arXiv},
         year = 2025,
        month = aug,
          eid = {arXiv:2508.04791},
        pages = {arXiv:2508.04791},
          doi = {10.48550/arXiv.2508.04791},
archivePrefix = {arXiv},
       eprint = {2508.04791},
 primaryClass = {astro-ph.GA},
       adsurl = {https://scixplorer.org/abs/2025arXiv250804791F}
}

@ARTICLE{Schouws2025ApJ...988...19S,
       author = {{Schouws}, Sander and {Bouwens}, Rychard J. and {Ormerod}, Katherine and {Smit}, Renske and {Algera}, Hiddo and {Sommovigo}, Laura and {Hodge}, Jacqueline and {Ferrara}, Andrea and {Oesch}, Pascal A. and {Rowland}, Lucie E. and {van Leeuwen}, Ivana and {Stefanon}, Mauro and {Herard-Demanche}, Thomas and {Fudamoto}, Yoshinobu and {R{\"o}ttgering}, Huub and {van der Werf}, Paul},
        title = "{Detection of [O III]$_{88 {\ensuremath{\mu}}m}$ in JADES-GS-z14-0 at z = 14.1793}",
      journal = {ApJ},
         year = 2025,
        month = jul,
       volume = {988},
       number = {1},
          eid = {19},
        pages = {19},
          doi = {10.3847/1538-4357/adbf1b},
archivePrefix = {arXiv},
       eprint = {2409.20549},
 primaryClass = {astro-ph.GA},
       adsurl = {https://scixplorer.org/abs/2025ApJ...988...19S}
}

@ARTICLE{ObservationsTimeAllocationCommittee2025arXiv250510574O,
       author = {{Roman Observations Time Allocation Committee} and {Core Community Survey Definition Committees}},
        title = "{Roman Observations Time Allocation Committee: Final Report and Recommendations}",
      journal = {arXiv},
         year = 2025,
        month = may,
          eid = {arXiv:2505.10574},
        pages = {arXiv:2505.10574},
          doi = {10.48550/arXiv.2505.10574},
archivePrefix = {arXiv},
       eprint = {2505.10574},
 primaryClass = {astro-ph.IM},
       adsurl = {https://scixplorer.org/abs/2025arXiv250510574O}
}

@ARTICLE{Rojas-Ruiz2025ApJ...985...80R,
       author = {{Rojas-Ruiz}, Sof{\'\i}a and {Bagley}, Micaela and {Roberts-Borsani}, Guido and {Treu}, Tommaso and {Finkelstein}, Steven L. and {Morishita}, Takahiro and {Leethochawalit}, Nicha and {Mason}, Charlotte and {Ba{\~n}ados}, Eduardo and {Trenti}, Michele and {Stiavelli}, Massimo and {Yung}, L.~Y. Aaron and {Arrabal Haro}, Pablo and {Somerville}, Rachel S. and {Soto}, Christian},
        title = "{The BoRG-JWST Survey: Abundance and Mass-to-light Ratio of Luminous z = 7─9 Galaxies from Independent Sight Lines with NIRSpec}",
      journal = {ApJ},
         year = 2025,
        month = may,
       volume = {985},
       number = {1},
          eid = {80},
        pages = {80},
          doi = {10.3847/1538-4357/adc67d},
archivePrefix = {arXiv},
       eprint = {2408.00843},
 primaryClass = {astro-ph.GA},
       adsurl = {https://scixplorer.org/abs/2025ApJ...985...80R}
}

@ARTICLE{Asada2025ApJ...983L...2A,
       author = {{Asada}, Yoshihisa and {Desprez}, Guillaume and {Willott}, Chris J. and {Sawicki}, Marcin and {Brada{\v{c}}}, Maru{\v{s}}a and {Brammer}, Gabriel and {Dubath}, Florian and {Iyer}, Kartheik G. and {Martis}, Nicholas S. and {Muzzin}, Adam and {Noirot}, Ga{\"e}l and {Paltani}, St{\'e}phane and {Sarrouh}, Ghassan T.~E. and {Harshan}, Anishya and {Markov}, Vladan},
        title = "{Improving Photometric Redshifts of Epoch of Reionization Galaxies: A New Empirical Transmission Curve with Neutral Hydrogen Damping Wing Ly{\ensuremath{\alpha}} Absorption}",
      journal = {ApJL},
         year = 2025,
        month = apr,
       volume = {983},
       number = {1},
          eid = {L2},
        pages = {L2},
          doi = {10.3847/2041-8213/adc388},
archivePrefix = {arXiv},
       eprint = {2410.21543},
 primaryClass = {astro-ph.GA},
       adsurl = {https://scixplorer.org/abs/2025ApJ...983L...2A}
}

@ARTICLE{Roberts-Borsani2025ApJ...983...18R,
       author = {{Roberts-Borsani}, Guido and {Bagley}, Micaela and {Rojas-Ruiz}, Sof{\'\i}a and {Treu}, Tommaso and {Morishita}, Takahiro and {Finkelstein}, Steven L. and {Trenti}, Michele and {Arrabal Haro}, Pablo and {Ba{\~n}ados}, Eduardo and {Ch{\'a}vez Ortiz}, {\'O}scar A. and {Chworowsky}, Katherine and {Hutchison}, Taylor A. and {Larson}, Rebecca L. and {Leethochawalit}, Nicha and {Leung}, Gene C.~K. and {Mason}, Charlotte and {Somerville}, Rachel S. and {Stiavelli}, Massimo and {Yung}, L.~Y. Aaron and {Kassin}, Susan A. and {Soto}, Christian},
        title = "{The BoRG-JWST Survey: Program Overview and First Confirmations of Luminous Reionization-era Galaxies from Pure-parallel Observations}",
      journal = {ApJ},
         year = 2025,
        month = apr,
       volume = {983},
       number = {1},
          eid = {18},
        pages = {18},
          doi = {10.3847/1538-4357/adba60},
archivePrefix = {arXiv},
       eprint = {2407.17551},
 primaryClass = {astro-ph.GA},
       adsurl = {https://scixplorer.org/abs/2025ApJ...983...18R}
}

@ARTICLE{Alvarez-Marquez2025A&A...695A.250A,
       author = {{{\'A}lvarez-M{\'a}rquez}, J. and {Crespo G{\'o}mez}, A. and {Colina}, L. and {Langeroodi}, D. and {Marques-Chaves}, R. and {Prieto-Jim{\'e}nez}, C. and {Bik}, A. and {Alonso-Herrero}, A. and {Boogaard}, L. and {Costantin}, L. and {Garc{\'\i}a-Mar{\'\i}n}, M. and {Gillman}, S. and {Hjorth}, J. and {Iani}, E. and {Jermann}, I. and {Labiano}, A. and {Melinder}, J. and {Meyer}, R. and {{\"O}stlin}, G. and {P{\'e}rez-Gonz{\'a}lez}, P.~G. and {Rinaldi}, P. and {Walter}, F. and {van der Werf}, P. and {Wright}, G.},
        title = "{Insight into the starburst nature of Galaxy GN-z11 with JWST MIRI spectroscopy}",
      journal = {A\&A},
         year = 2025,
        month = mar,
       volume = {695},
          eid = {A250},
        pages = {A250},
          doi = {10.1051/0004-6361/202451731},
archivePrefix = {arXiv},
       eprint = {2412.12826},
 primaryClass = {astro-ph.GA},
       adsurl = {https://scixplorer.org/abs/2025A&A...695A.250A}
}

@ARTICLE{Harikane2025ApJ...980..138H,
       author = {{Harikane}, Yuichi and {Inoue}, Akio K. and {Ellis}, Richard S. and {Ouchi}, Masami and {Nakazato}, Yurina and {Yoshida}, Naoki and {Ono}, Yoshiaki and {Sun}, Fengwu and {Sato}, Riku A. and {Ferrami}, Giovanni and {Fujimoto}, Seiji and {Kashikawa}, Nobunari and {McLeod}, Derek J. and {P{\'e}rez-Gonz{\'a}lez}, Pablo G. and {Sawicki}, Marcin and {Sugahara}, Yuma and {Xu}, Yi and {Yamanaka}, Satoshi and {Carnall}, Adam C. and {Cullen}, Fergus and {Dunlop}, James S. and {Egami}, Eiichi and {Grogin}, Norman and {Isobe}, Yuki and {Koekemoer}, Anton M. and {Laporte}, Nicolas and {Lee}, Chien-Hsiu and {Magee}, Dan and {Matsuo}, Hiroshi and {Matsuoka}, Yoshiki and {Mawatari}, Ken and {Nakajima}, Kimihiko and {Nakane}, Minami and {Tamura}, Yoichi and {Umeda}, Hiroya and {Yanagisawa}, Hiroto},
        title = "{JWST, ALMA, and Keck Spectroscopic Constraints on the UV Luminosity Functions at z {\ensuremath{\sim}} 7─14: Clumpiness and Compactness of the Brightest Galaxies in the Early Universe}",
      journal = {ApJ},
         year = 2025,
        month = feb,
       volume = {980},
       number = {1},
          eid = {138},
        pages = {138},
          doi = {10.3847/1538-4357/ad9b2c},
archivePrefix = {arXiv},
       eprint = {2406.18352},
 primaryClass = {astro-ph.GA},
       adsurl = {https://scixplorer.org/abs/2025ApJ...980..138H}
}

@ARTICLE{Hutter2025A&A...694A.254H,
       author = {{Hutter}, Anne and {Cueto}, Elie R. and {Dayal}, Pratika and {Gottl{\"o}ber}, Stefan and {Trebitsch}, Maxime and {Yepes}, Gustavo},
        title = "{ASTRAEUS: X. Indications of a top-heavy initial mass function in highly star-forming galaxies from JWST observations at z > 10}",
      journal = {A\&A},
         year = 2025,
        month = feb,
       volume = {694},
          eid = {A254},
        pages = {A254},
          doi = {10.1051/0004-6361/202452460},
archivePrefix = {arXiv},
       eprint = {2410.00730},
 primaryClass = {astro-ph.GA},
       adsurl = {https://scixplorer.org/abs/2025A&A...694A.254H}
}

@ARTICLE{Fujimoto2024ApJ...977..250F,
       author = {{Fujimoto}, Seiji and {Wang}, Bingjie and {Weaver}, John R. and {Kokorev}, Vasily and {Atek}, Hakim and {Bezanson}, Rachel and {Labbe}, Ivo and {Brammer}, Gabriel and {Greene}, Jenny E. and {Chemerynska}, Iryna and {Dayal}, Pratika and {de Graaff}, Anna and {Furtak}, Lukas J. and {Oesch}, Pascal A. and {Setton}, David J. and {Price}, Sedona H. and {Miller}, Tim B. and {Williams}, Christina C. and {Whitaker}, Katherine E. and {Zitrin}, Adi and {Cutler}, Sam E. and {Leja}, Joel and {Pan}, Richard and {Coe}, Dan and {van Dokkum}, Pieter and {Feldmann}, Robert and {Fudamoto}, Yoshinobu and {Goulding}, Andy D. and {Khullar}, Gourav and {Marchesini}, Danilo and {Maseda}, Michael and {Nanayakkara}, Themiya and {Nelson}, Erica J. and {Smit}, Renske and {Stefanon}, Mauro and {Weibel}, Andrea},
        title = "{UNCOVER: A NIRSpec Census of Lensed Galaxies at z = 8.50─13.08 Probing a High-AGN Fraction and Ionized Bubbles in the Shadow}",
      journal = {ApJ},
         year = 2024,
        month = dec,
       volume = {977},
       number = {2},
          eid = {250},
        pages = {250},
          doi = {10.3847/1538-4357/ad9027},
archivePrefix = {arXiv},
       eprint = {2308.11609},
 primaryClass = {astro-ph.GA},
       adsurl = {https://scixplorer.org/abs/2024ApJ...977..250F}
}

@ARTICLE{Gelli2024ApJ...975..192G,
       author = {{Gelli}, Viola and {Mason}, Charlotte and {Hayward}, Christopher C.},
        title = "{The Impact of Mass-dependent Stochasticity at Cosmic Dawn}",
      journal = {ApJ},
         year = 2024,
        month = nov,
       volume = {975},
       number = {2},
          eid = {192},
        pages = {192},
          doi = {10.3847/1538-4357/ad7b36},
archivePrefix = {arXiv},
       eprint = {2405.13108},
 primaryClass = {astro-ph.GA},
       adsurl = {https://scixplorer.org/abs/2024ApJ...975..192G}
}

@ARTICLE{Li2024A&A...690A.108L,
       author = {{Li}, Zhaozhou and {Dekel}, Avishai and {Sarkar}, Kartick C. and {Aung}, Han and {Giavalisco}, Mauro and {Mandelker}, Nir and {Tacchella}, Sandro},
        title = "{Feedback-free starbursts at cosmic dawn: Observable predictions for JWST}",
      journal = {A\&A},
         year = 2024,
        month = oct,
       volume = {690},
          eid = {A108},
        pages = {A108},
          doi = {10.1051/0004-6361/202348727},
archivePrefix = {arXiv},
       eprint = {2311.14662},
 primaryClass = {astro-ph.GA},
       adsurl = {https://scixplorer.org/abs/2024A&A...690A.108L}
}

@ARTICLE{Carniani2024Natur.633..318C,
       author = {{Carniani}, Stefano and {Hainline}, Kevin and {D'Eugenio}, Francesco and {Eisenstein}, Daniel J. and {Jakobsen}, Peter and {Witstok}, Joris and {Johnson}, Benjamin D. and {Chevallard}, Jacopo and {Maiolino}, Roberto and {Helton}, Jakob M. and {Willott}, Chris and {Robertson}, Brant and {Alberts}, Stacey and {Arribas}, Santiago and {Baker}, William M. and {Bhatawdekar}, Rachana and {Boyett}, Kristan and {Bunker}, Andrew J. and {Cameron}, Alex J. and {Cargile}, Phillip A. and {Charlot}, St{\'e}phane and {Curti}, Mirko and {Curtis-Lake}, Emma and {Egami}, Eiichi and {Giardino}, Giovanna and {Isaak}, Kate and {Ji}, Zhiyuan and {Jones}, Gareth C. and {Kumari}, Nimisha and {Maseda}, Michael V. and {Parlanti}, Eleonora and {P{\'e}rez-Gonz{\'a}lez}, Pablo G. and {Rawle}, Tim and {Rieke}, George and {Rieke}, Marcia and {Del Pino}, Bruno Rodr{\'\i}guez and {Saxena}, Aayush and {Scholtz}, Jan and {Smit}, Renske and {Sun}, Fengwu and {Tacchella}, Sandro and {{\"U}bler}, Hannah and {Venturi}, Giacomo and {Williams}, Christina C. and {Willmer}, Christopher N.~A.},
        title = "{Spectroscopic confirmation of two luminous galaxies at a redshift of 14}",
      journal = {Natur},
         year = 2024,
        month = sep,
       volume = {633},
       number = {8029},
        pages = {318-322},
          doi = {10.1038/s41586-024-07860-9},
archivePrefix = {arXiv},
       eprint = {2405.18485},
 primaryClass = {astro-ph.GA},
       adsurl = {https://scixplorer.org/abs/2024Natur.633..318C}
}

@ARTICLE{Donnan2024MNRAS.533.3222D,
       author = {{Donnan}, C.~T. and {McLure}, R.~J. and {Dunlop}, J.~S. and {McLeod}, D.~J. and {Magee}, D. and {Arellano-C{\'o}rdova}, K.~Z. and {Barrufet}, L. and {Begley}, R. and {Bowler}, R.~A.~A. and {Carnall}, A.~C. and {Cullen}, F. and {Ellis}, R.~S. and {Fontana}, A. and {Illingworth}, G.~D. and {Grogin}, N.~A. and {Hamadouche}, M.~L. and {Koekemoer}, A.~M. and {Liu}, F.-Y. and {Mason}, C. and {Santini}, P. and {Stanton}, T.~M.},
        title = "{JWST PRIMER: a new multifield determination of the evolving galaxy UV luminosity function at redshifts z ≃ 9 - 15}",
      journal = {MNRAS},
         year = 2024,
        month = sep,
       volume = {533},
       number = {3},
        pages = {3222-3237},
          doi = {10.1093/mnras/stae2037},
archivePrefix = {arXiv},
       eprint = {2403.03171},
 primaryClass = {astro-ph.GA},
       adsurl = {https://scixplorer.org/abs/2024MNRAS.533.3222D}
}

@ARTICLE{Castellano2024ApJ...972..143C,
       author = {{Castellano}, Marco and {Napolitano}, Lorenzo and {Fontana}, Adriano and {Roberts-Borsani}, Guido and {Treu}, Tommaso and {Vanzella}, Eros and {Zavala}, Jorge A. and {Arrabal Haro}, Pablo and {Calabr{\`o}}, Antonello and {Llerena}, Mario and {Mascia}, Sara and {Merlin}, Emiliano and {Paris}, Diego and {Pentericci}, Laura and {Santini}, Paola and {Bakx}, Tom J.~L.~C. and {Bergamini}, Pietro and {Cupani}, Guido and {Dickinson}, Mark and {Filippenko}, Alexei V. and {Glazebrook}, Karl and {Grillo}, Claudio and {Kelly}, Patrick L. and {Malkan}, Matthew A. and {Mason}, Charlotte A. and {Morishita}, Takahiro and {Nanayakkara}, Themiya and {Rosati}, Piero and {Sani}, Eleonora and {Wang}, Xin and {Yoon}, Ilsang},
        title = "{JWST NIRSpec Spectroscopy of the Remarkable Bright Galaxy GHZ2/GLASS-z12 at Redshift 12.34}",
      journal = {ApJ},
         year = 2024,
        month = sep,
       volume = {972},
       number = {2},
          eid = {143},
        pages = {143},
          doi = {10.3847/1538-4357/ad5f88},
archivePrefix = {arXiv},
       eprint = {2403.10238},
 primaryClass = {astro-ph.GA},
       adsurl = {https://scixplorer.org/abs/2024ApJ...972..143C}
}

@ARTICLE{Finkelstein2024ApJ...969L...2F,
       author = {{Finkelstein}, Steven L. and {Leung}, Gene C.~K. and {Bagley}, Micaela B. and {Dickinson}, Mark and {Ferguson}, Henry C. and {Papovich}, Casey and {Akins}, Hollis B. and {Arrabal Haro}, Pablo and {Dav{\'e}}, Romeel and {Dekel}, Avishai and {Kartaltepe}, Jeyhan S. and {Kocevski}, Dale D. and {Koekemoer}, Anton M. and {Pirzkal}, Nor and {Somerville}, Rachel S. and {Yung}, L.~Y. Aaron and {Amor{\'\i}n}, Ricardo O. and {Backhaus}, Bren E. and {Behroozi}, Peter and {Bisigello}, Laura and {Bromm}, Volker and {Casey}, Caitlin M. and {Ch{\'a}vez Ortiz}, {\'O}scar A. and {Cheng}, Yingjie and {Chworowsky}, Katherine and {Cleri}, Nikko J. and {Cooper}, M.~C. and {Davis}, Kelcey and {de la Vega}, Alexander and {Elbaz}, David and {Franco}, Maximilien and {Fontana}, Adriano and {Fujimoto}, Seiji and {Giavalisco}, Mauro and {Grogin}, Norman A. and {Holwerda}, Benne W. and {Huertas-Company}, Marc and {Hirschmann}, Michaela and {Iyer}, Kartheik G. and {Jogee}, Shardha and {Jung}, Intae and {Larson}, Rebecca L. and {Lucas}, Ray A. and {Mobasher}, Bahram and {Morales}, Alexa M. and {Morley}, Caroline V. and {Mukherjee}, Sagnick and {P{\'e}rez-Gonz{\'a}lez}, Pablo G. and {Ravindranath}, Swara and {Rodighiero}, Giulia and {Rowland}, Melanie J. and {Tacchella}, Sandro and {Taylor}, Anthony J. and {Trump}, Jonathan R. and {Wilkins}, Stephen M.},
        title = "{The Complete CEERS Early Universe Galaxy Sample: A Surprisingly Slow Evolution of the Space Density of Bright Galaxies at z {\ensuremath{\sim}} 8.5─14.5}",
      journal = {ApJL},
         year = 2024,
        month = jul,
       volume = {969},
       number = {1},
          eid = {L2},
        pages = {L2},
          doi = {10.3847/2041-8213/ad4495},
archivePrefix = {arXiv},
       eprint = {2311.04279},
 primaryClass = {astro-ph.GA},
       adsurl = {https://scixplorer.org/abs/2024ApJ...969L...2F}
}

@ARTICLE{Boyett2024NatAs...8..657B,
       author = {{Boyett}, Kristan and {Trenti}, Michele and {Leethochawalit}, Nicha and {Calabr{\'o}}, Antonello and {Metha}, Benjamin and {Roberts-Borsani}, Guido and {Dalmasso}, Nicol{\'o} and {Yang}, Lilan and {Santini}, Paola and {Treu}, Tommaso and {Jones}, Tucker and {Henry}, Alaina and {Mason}, Charlotte A. and {Morishita}, Takahiro and {Nanayakkara}, Themiya and {Roy}, Namrata and {Wang}, Xin and {Fontana}, Adriano and {Merlin}, Emiliano and {Castellano}, Marco and {Paris}, Diego and {Brada{\v{c}}}, Maru{\v{s}}a and {Malkan}, Matt and {Marchesini}, Danilo and {Mascia}, Sara and {Glazebrook}, Karl and {Pentericci}, Laura and {Vanzella}, Eros and {Vulcani}, Benedetta},
        title = "{A massive interacting galaxy 510 million years after the Big Bang}",
      journal = {NatAs},
         year = 2024,
        month = may,
       volume = {8},
        pages = {657-672},
          doi = {10.1038/s41550-024-02218-7},
archivePrefix = {arXiv},
       eprint = {2303.00306},
 primaryClass = {astro-ph.GA},
       adsurl = {https://scixplorer.org/abs/2024NatAs...8..657B}
}

@ARTICLE{Casey2024ApJ...965...98C,
       author = {{Casey}, Caitlin M. and {Akins}, Hollis B. and {Shuntov}, Marko and {Ilbert}, Olivier and {Paquereau}, Louise and {Franco}, Maximilien and {Hayward}, Christopher C. and {Finkelstein}, Steven L. and {Boylan-Kolchin}, Michael and {Robertson}, Brant E. and {Allen}, Natalie and {Brinch}, Malte and {Cooper}, Olivia R. and {Ding}, Xuheng and {Drakos}, Nicole E. and {Faisst}, Andreas L. and {Fujimoto}, Seiji and {Gillman}, Steven and {Harish}, Santosh and {Hirschmann}, Michaela and {Jin}, Shuowen and {Kartaltepe}, Jeyhan S. and {Koekemoer}, Anton M. and {Kokorev}, Vasily and {Liu}, Daizhong and {Long}, Arianna S. and {Magdis}, Georgios and {Maraston}, Claudia and {Martin}, Crystal L. and {McCracken}, Henry Joy and {McKinney}, Jed and {Mobasher}, Bahram and {Rhodes}, Jason and {Rich}, R. Michael and {Sanders}, David B. and {Silverman}, John D. and {Toft}, Sune and {Vijayan}, Aswin P. and {Weaver}, John R. and {Wilkins}, Stephen M. and {Yang}, Lilan and {Zavala}, Jorge A.},
        title = "{COSMOS-Web: Intrinsically Luminous z {\ensuremath{\gtrsim}} 10 Galaxy Candidates Test Early Stellar Mass Assembly}",
      journal = {ApJ},
         year = 2024,
        month = apr,
       volume = {965},
       number = {1},
          eid = {98},
        pages = {98},
          doi = {10.3847/1538-4357/ad2075},
archivePrefix = {arXiv},
       eprint = {2308.10932},
 primaryClass = {astro-ph.GA},
       adsurl = {https://scixplorer.org/abs/2024ApJ...965...98C}
}

@ARTICLE{Maiolino2024Natur.627...59M,
       author = {{Maiolino}, Roberto and {Scholtz}, Jan and {Witstok}, Joris and {Carniani}, Stefano and {D'Eugenio}, Francesco and {de Graaff}, Anna and {{\"U}bler}, Hannah and {Tacchella}, Sandro and {Curtis-Lake}, Emma and {Arribas}, Santiago and {Bunker}, Andrew and {Charlot}, St{\'e}phane and {Chevallard}, Jacopo and {Curti}, Mirko and {Looser}, Tobias J. and {Maseda}, Michael V. and {Rawle}, Timothy D. and {Rodr{\'\i}guez del Pino}, Bruno and {Willott}, Chris J. and {Egami}, Eiichi and {Eisenstein}, Daniel J. and {Hainline}, Kevin N. and {Robertson}, Brant and {Williams}, Christina C. and {Willmer}, Christopher N.~A. and {Baker}, William M. and {Boyett}, Kristan and {DeCoursey}, Christa and {Fabian}, Andrew C. and {Helton}, Jakob M. and {Ji}, Zhiyuan and {Jones}, Gareth C. and {Kumari}, Nimisha and {Laporte}, Nicolas and {Nelson}, Erica J. and {Perna}, Michele and {Sandles}, Lester and {Shivaei}, Irene and {Sun}, Fengwu},
        title = "{A small and vigorous black hole in the early Universe}",
      journal = {Natur},
         year = 2024,
        month = mar,
       volume = {627},
       number = {8002},
        pages = {59-63},
          doi = {10.1038/s41586-024-07052-5},
archivePrefix = {arXiv},
       eprint = {2305.12492},
 primaryClass = {astro-ph.GA},
       adsurl = {https://scixplorer.org/abs/2024Natur.627...59M}
}

@ARTICLE{Bagley2024ApJ...961..209B,
       author = {{Bagley}, Micaela B. and {Finkelstein}, Steven L. and {Rojas-Ruiz}, Sof{\'\i}a and {Diekmann}, James and {Finkelstein}, Keely D. and {Song}, Mimi and {Papovich}, Casey and {Somerville}, Rachel S. and {Baronchelli}, Ivano and {Dai}, Y. Sophia},
        title = "{Bright z {\ensuremath{\sim}} 9 Galaxies in Parallel: The Bright End of the Rest-frame UV Luminosity Function from HST Parallel Programs}",
      journal = {ApJ},
         year = 2024,
        month = feb,
       volume = {961},
       number = {2},
          eid = {209},
        pages = {209},
          doi = {10.3847/1538-4357/ad09dc},
archivePrefix = {arXiv},
       eprint = {2205.12980},
 primaryClass = {astro-ph.GA},
       adsurl = {https://scixplorer.org/abs/2024ApJ...961..209B}
}

@ARTICLE{Yung2024MNRAS.527.5929Y,
       author = {{Yung}, L.~Y. Aaron and {Somerville}, Rachel S. and {Finkelstein}, Steven L. and {Wilkins}, Stephen M. and {Gardner}, Jonathan P.},
        title = "{Are the ultra-high-redshift galaxies at z > 10 surprising in the context of standard galaxy formation models?}",
      journal = {MNRAS},
         year = 2024,
        month = jan,
       volume = {527},
       number = {3},
        pages = {5929-5948},
          doi = {10.1093/mnras/stad3484},
archivePrefix = {arXiv},
       eprint = {2304.04348},
 primaryClass = {astro-ph.GA},
       adsurl = {https://scixplorer.org/abs/2024MNRAS.527.5929Y}
}

@ARTICLE{Harikane2024ApJ...960...56H,
       author = {{Harikane}, Yuichi and {Nakajima}, Kimihiko and {Ouchi}, Masami and {Umeda}, Hiroya and {Isobe}, Yuki and {Ono}, Yoshiaki and {Xu}, Yi and {Zhang}, Yechi},
        title = "{Pure Spectroscopic Constraints on UV Luminosity Functions and Cosmic Star Formation History from 25 Galaxies at z $_{spec}$ = 8.61-13.20 Confirmed with JWST/NIRSpec}",
      journal = {ApJ},
         year = 2024,
        month = jan,
       volume = {960},
       number = {1},
          eid = {56},
        pages = {56},
          doi = {10.3847/1538-4357/ad0b7e},
archivePrefix = {arXiv},
       eprint = {2304.06658},
 primaryClass = {astro-ph.GA},
       adsurl = {https://scixplorer.org/abs/2024ApJ...960...56H}
}

@ARTICLE{Marques-Chaves2024A&A...681A..30M,
       author = {{Marques-Chaves}, R. and {Schaerer}, D. and {Kuruvanthodi}, A. and {Korber}, D. and {Prantzos}, N. and {Charbonnel}, C. and {Weibel}, A. and {Izotov}, Y.~I. and {Messa}, M. and {Brammer}, G. and {Dessauges-Zavadsky}, M. and {Oesch}, P.},
        title = "{Extreme N-emitters at high redshift: Possible signatures of supermassive stars and globular cluster or black hole formation in action}",
      journal = {A\&A},
         year = 2024,
        month = jan,
       volume = {681},
          eid = {A30},
        pages = {A30},
          doi = {10.1051/0004-6361/202347411},
archivePrefix = {arXiv},
       eprint = {2307.04234},
 primaryClass = {astro-ph.GA},
       adsurl = {https://scixplorer.org/abs/2024A&A...681A..30M}
}

@ARTICLE{Shen2023MNRAS.525.3254S,
       author = {{Shen}, Xuejian and {Vogelsberger}, Mark and {Boylan-Kolchin}, Michael and {Tacchella}, Sandro and {Kannan}, Rahul},
        title = "{The impact of UV variability on the abundance of bright galaxies at z {\ensuremath{\geq}} 9}",
      journal = {MNRAS},
         year = 2023,
        month = nov,
       volume = {525},
       number = {3},
        pages = {3254-3261},
          doi = {10.1093/mnras/stad2508},
archivePrefix = {arXiv},
       eprint = {2305.05679},
 primaryClass = {astro-ph.GA},
       adsurl = {https://scixplorer.org/abs/2023MNRAS.525.3254S}
}

@ARTICLE{Sun2023ApJ...955L..35S,
       author = {{Sun}, Guochao and {Faucher-Gigu{\`e}re}, Claude-Andr{\'e} and {Hayward}, Christopher C. and {Shen}, Xuejian and {Wetzel}, Andrew and {Cochrane}, Rachel K.},
        title = "{Bursty Star Formation Naturally Explains the Abundance of Bright Galaxies at Cosmic Dawn}",
      journal = {ApJL},
         year = 2023,
        month = oct,
       volume = {955},
       number = {2},
          eid = {L35},
        pages = {L35},
          doi = {10.3847/2041-8213/acf85a},
archivePrefix = {arXiv},
       eprint = {2307.15305},
 primaryClass = {astro-ph.GA},
       adsurl = {https://scixplorer.org/abs/2023ApJ...955L..35S}
}

@ARTICLE{Bunker2023A&A...677A..88B,
       author = {{Bunker}, Andrew J. and {Saxena}, Aayush and {Cameron}, Alex J. and {Willott}, Chris J. and {Curtis-Lake}, Emma and {Jakobsen}, Peter and {Carniani}, Stefano and {Smit}, Renske and {Maiolino}, Roberto and {Witstok}, Joris and {Curti}, Mirko and {D'Eugenio}, Francesco and {Jones}, Gareth C. and {Ferruit}, Pierre and {Arribas}, Santiago and {Charlot}, Stephane and {Chevallard}, Jacopo and {Giardino}, Giovanna and {de Graaff}, Anna and {Looser}, Tobias J. and {L{\"u}tzgendorf}, Nora and {Maseda}, Michael V. and {Rawle}, Tim and {Rix}, Hans-Walter and {Del Pino}, Bruno Rodr{\'\i}guez and {Alberts}, Stacey and {Egami}, Eiichi and {Eisenstein}, Daniel J. and {Endsley}, Ryan and {Hainline}, Kevin and {Hausen}, Ryan and {Johnson}, Benjamin D. and {Rieke}, George and {Rieke}, Marcia and {Robertson}, Brant E. and {Shivaei}, Irene and {Stark}, Daniel P. and {Sun}, Fengwu and {Tacchella}, Sandro and {Tang}, Mengtao and {Williams}, Christina C. and {Willmer}, Christopher N.~A. and {Baker}, William M. and {Baum}, Stefi and {Bhatawdekar}, Rachana and {Bowler}, Rebecca and {Boyett}, Kristan and {Chen}, Zuyi and {Circosta}, Chiara and {Helton}, Jakob M. and {Ji}, Zhiyuan and {Kumari}, Nimisha and {Lyu}, Jianwei and {Nelson}, Erica and {Parlanti}, Eleonora and {Perna}, Michele and {Sandles}, Lester and {Scholtz}, Jan and {Suess}, Katherine A. and {Topping}, Michael W. and {{\"U}bler}, Hannah and {Wallace}, Imaan E.~B. and {Whitler}, Lily},
        title = "{JADES NIRSpec Spectroscopy of GN-z11: Lyman-{\ensuremath{\alpha}} emission and possible enhanced nitrogen abundance in a z = 10.60 luminous galaxy}",
      journal = {A\&A},
         year = 2023,
        month = sep,
       volume = {677},
          eid = {A88},
        pages = {A88},
          doi = {10.1051/0004-6361/202346159},
archivePrefix = {arXiv},
       eprint = {2302.07256},
 primaryClass = {astro-ph.GA},
       adsurl = {https://scixplorer.org/abs/2023A&A...677A..88B}
}

@ARTICLE{Dekel2023MNRAS.523.3201D,
       author = {{Dekel}, Avishai and {Sarkar}, Kartick C. and {Birnboim}, Yuval and {Mandelker}, Nir and {Li}, Zhaozhou},
        title = "{Efficient formation of massive galaxies at cosmic dawn by feedback-free starbursts}",
      journal = {MNRAS},
         year = 2023,
        month = aug,
       volume = {523},
       number = {3},
        pages = {3201-3218},
          doi = {10.1093/mnras/stad1557},
archivePrefix = {arXiv},
       eprint = {2303.04827},
 primaryClass = {astro-ph.GA},
       adsurl = {https://scixplorer.org/abs/2023MNRAS.523.3201D}
}

@ARTICLE{Larson2023ApJ...953L..29L,
       author = {{Larson}, Rebecca L. and {Finkelstein}, Steven L. and {Kocevski}, Dale D. and {Hutchison}, Taylor A. and {Trump}, Jonathan R. and {Arrabal Haro}, Pablo and {Bromm}, Volker and {Cleri}, Nikko J. and {Dickinson}, Mark and {Fujimoto}, Seiji and {Kartaltepe}, Jeyhan S. and {Koekemoer}, Anton M. and {Papovich}, Casey and {Pirzkal}, Nor and {Tacchella}, Sandro and {Zavala}, Jorge A. and {Bagley}, Micaela and {Behroozi}, Peter and {Champagne}, Jaclyn B. and {Cole}, Justin W. and {Jung}, Intae and {Morales}, Alexa M. and {Yang}, Guang and {Zhang}, Haowen and {Zitrin}, Adi and {Amor{\'\i}n}, Ricardo O. and {Burgarella}, Denis and {Casey}, Caitlin M. and {Ch{\'a}vez Ortiz}, {\'O}scar A. and {Cox}, Isabella G. and {Chworowsky}, Katherine and {Fontana}, Adriano and {Gawiser}, Eric and {Grazian}, Andrea and {Grogin}, Norman A. and {Harish}, Santosh and {Hathi}, Nimish P. and {Hirschmann}, Michaela and {Holwerda}, Benne W. and {Juneau}, St{\'e}phanie and {Leung}, Gene C.~K. and {Lucas}, Ray A. and {McGrath}, Elizabeth J. and {P{\'e}rez-Gonz{\'a}lez}, Pablo G. and {Rigby}, Jane R. and {Seill{\'e}}, Lise-Marie and {Simons}, Raymond C. and {de La Vega}, Alexander and {Weiner}, Benjamin J. and {Wilkins}, Stephen M. and {Yung}, L.~Y. Aaron and {Ceers Team}},
        title = "{A CEERS Discovery of an Accreting Supermassive Black Hole 570 Myr after the Big Bang: Identifying a Progenitor of Massive z > 6 Quasars}",
      journal = {ApJL},
         year = 2023,
        month = aug,
       volume = {953},
       number = {2},
          eid = {L29},
        pages = {L29},
          doi = {10.3847/2041-8213/ace619},
archivePrefix = {arXiv},
       eprint = {2303.08918},
 primaryClass = {astro-ph.GA},
       adsurl = {https://scixplorer.org/abs/2023ApJ...953L..29L}
}

@ARTICLE{Ferrara2023MNRAS.522.3986F,
       author = {{Ferrara}, Andrea and {Pallottini}, Andrea and {Dayal}, Pratika},
        title = "{On the stunning abundance of super-early, luminous galaxies revealed by JWST}",
      journal = {MNRAS},
         year = 2023,
        month = jul,
       volume = {522},
       number = {3},
        pages = {3986-3991},
          doi = {10.1093/mnras/stad1095},
archivePrefix = {arXiv},
       eprint = {2208.00720},
 primaryClass = {astro-ph.GA},
       adsurl = {https://scixplorer.org/abs/2023MNRAS.522.3986F}
}

@ARTICLE{Tacchella2023ApJ...952...74T,
       author = {{Tacchella}, Sandro and {Eisenstein}, Daniel J. and {Hainline}, Kevin and {Johnson}, Benjamin D. and {Baker}, William M. and {Helton}, Jakob M. and {Robertson}, Brant and {Suess}, Katherine A. and {Chen}, Zuyi and {Nelson}, Erica and {Pusk{\'a}s}, D{\'a}vid and {Sun}, Fengwu and {Alberts}, Stacey and {Egami}, Eiichi and {Hausen}, Ryan and {Rieke}, George and {Rieke}, Marcia and {Shivaei}, Irene and {Williams}, Christina C. and {Willmer}, Christopher N.~A. and {Bunker}, Andrew and {Cameron}, Alex J. and {Carniani}, Stefano and {Charlot}, Stephane and {Curti}, Mirko and {Curtis-Lake}, Emma and {Looser}, Tobias J. and {Maiolino}, Roberto and {Maseda}, Michael V. and {Rawle}, Tim and {Rix}, Hans-Walter and {Smit}, Renske and {{\"U}bler}, Hannah and {Willott}, Chris and {Witstok}, Joris and {Baum}, Stefi and {Bhatawdekar}, Rachana and {Boyett}, Kristan and {Danhaive}, A. Lola and {de Graaff}, Anna and {Endsley}, Ryan and {Ji}, Zhiyuan and {Lyu}, Jianwei and {Sandles}, Lester and {Saxena}, Aayush and {Scholtz}, Jan and {Topping}, Michael W. and {Whitler}, Lily},
        title = "{JADES Imaging of GN-z11: Revealing the Morphology and Environment of a Luminous Galaxy 430 Myr after the Big Bang}",
      journal = {ApJ},
         year = 2023,
        month = jul,
       volume = {952},
       number = {1},
          eid = {74},
        pages = {74},
          doi = {10.3847/1538-4357/acdbc6},
archivePrefix = {arXiv},
       eprint = {2302.07234},
 primaryClass = {astro-ph.GA},
       adsurl = {https://scixplorer.org/abs/2023ApJ...952...74T}
}

@ARTICLE{Mason2023MNRAS.521..497M,
       author = {{Mason}, Charlotte A. and {Trenti}, Michele and {Treu}, Tommaso},
        title = "{The brightest galaxies at cosmic dawn}",
      journal = {MNRAS},
         year = 2023,
        month = may,
       volume = {521},
       number = {1},
        pages = {497-503},
          doi = {10.1093/mnras/stad035},
archivePrefix = {arXiv},
       eprint = {2207.14808},
 primaryClass = {astro-ph.GA},
       adsurl = {https://scixplorer.org/abs/2023MNRAS.521..497M}
}

@ARTICLE{Harikane2023ApJS..265....5H,
       author = {{Harikane}, Yuichi and {Ouchi}, Masami and {Oguri}, Masamune and {Ono}, Yoshiaki and {Nakajima}, Kimihiko and {Isobe}, Yuki and {Umeda}, Hiroya and {Mawatari}, Ken and {Zhang}, Yechi},
        title = "{A Comprehensive Study of Galaxies at z 9-16 Found in the Early JWST Data: Ultraviolet Luminosity Functions and Cosmic Star Formation History at the Pre-reionization Epoch}",
      journal = {ApJS},
         year = 2023,
        month = mar,
       volume = {265},
       number = {1},
          eid = {5},
        pages = {5},
          doi = {10.3847/1538-4365/acaaa9},
archivePrefix = {arXiv},
       eprint = {2208.01612},
 primaryClass = {astro-ph.GA},
       adsurl = {https://scixplorer.org/abs/2023ApJS..265....5H}
}

@ARTICLE{Yung2023MNRAS.519.1578Y,
       author = {{Yung}, L.~Y. Aaron and {Somerville}, Rachel S. and {Finkelstein}, Steven L. and {Behroozi}, Peter and {Dav{\'e}}, Romeel and {Ferguson}, Henry C. and {Gardner}, Jonathan P. and {Popping}, Gerg{\"o} and {Malhotra}, Sangeeta and {Papovich}, Casey and {Rhoads}, James E. and {Bagley}, Micaela B. and {Hirschmann}, Michaela and {Koekemoer}, Anton M.},
        title = "{Semi-analytic forecasts for Roman - the beginning of a new era of deep-wide galaxy surveys}",
      journal = {MNRAS},
         year = 2023,
        month = feb,
       volume = {519},
       number = {1},
        pages = {1578-1600},
          doi = {10.1093/mnras/stac3595},
archivePrefix = {arXiv},
       eprint = {2210.04902},
 primaryClass = {astro-ph.GA},
       adsurl = {https://scixplorer.org/abs/2023MNRAS.519.1578Y}
}

@ARTICLE{Donnan2023MNRAS.518.6011D,
       author = {{Donnan}, C.~T. and {McLeod}, D.~J. and {Dunlop}, J.~S. and {McLure}, R.~J. and {Carnall}, A.~C. and {Begley}, R. and {Cullen}, F. and {Hamadouche}, M.~L. and {Bowler}, R.~A.~A. and {Magee}, D. and {McCracken}, H.~J. and {Milvang-Jensen}, B. and {Moneti}, A. and {Targett}, T.},
        title = "{The evolution of the galaxy UV luminosity function at redshifts z ≃ 8 - 15 from deep JWST and ground-based near-infrared imaging}",
      journal = {MNRAS},
         year = 2023,
        month = feb,
       volume = {518},
       number = {4},
        pages = {6011-6040},
          doi = {10.1093/mnras/stac3472},
archivePrefix = {arXiv},
       eprint = {2207.12356},
 primaryClass = {astro-ph.GA},
       adsurl = {https://scixplorer.org/abs/2023MNRAS.518.6011D}
}

@ARTICLE{Kauffmann2022A&A...667A..65K,
       author = {{Kauffmann}, O.~B. and {Ilbert}, O. and {Weaver}, J.~R. and {McCracken}, H.~J. and {Milvang-Jensen}, B. and {Brammer}, G. and {Davidzon}, I. and {Le F{\`e}vre}, O. and {Liu}, D. and {Mobasher}, B. and {Moneti}, A. and {Shuntov}, M. and {Toft}, S. and {Casey}, C.~M. and {Dunlop}, J.~S. and {Kartaltepe}, J.~S. and {Koekemoer}, A.~M. and {Sanders}, D.~B. and {Tresse}, L.},
        title = "{COSMOS2020: UV-selected galaxies at z {\ensuremath{\geq}} 7.5}",
      journal = {A\&A},
         year = 2022,
        month = nov,
       volume = {667},
          eid = {A65},
        pages = {A65},
          doi = {10.1051/0004-6361/202243088},
archivePrefix = {arXiv},
       eprint = {2207.11740},
 primaryClass = {astro-ph.GA},
       adsurl = {https://scixplorer.org/abs/2022A&A...667A..65K}
}

@ARTICLE{Inayoshi2022ApJ...938L..10I,
       author = {{Inayoshi}, Kohei and {Harikane}, Yuichi and {Inoue}, Akio K. and {Li}, Wenxiu and {Ho}, Luis C.},
        title = "{A Lower Bound of Star Formation Activity in Ultra-high-redshift Galaxies Detected with JWST: Implications for Stellar Populations and Radiation Sources}",
      journal = {ApJL},
         year = 2022,
        month = oct,
       volume = {938},
       number = {2},
          eid = {L10},
        pages = {L10},
          doi = {10.3847/2041-8213/ac9310},
archivePrefix = {arXiv},
       eprint = {2208.06872},
 primaryClass = {astro-ph.GA},
       adsurl = {https://scixplorer.org/abs/2022ApJ...938L..10I}
}

@ARTICLE{Finkelstein2022ApJ...928...52F,
       author = {{Finkelstein}, Steven L. and {Bagley}, Micaela and {Song}, Mimi and {Larson}, Rebecca and {Papovich}, Casey and {Dickinson}, Mark and {Finkelstein}, Keely D. and {Koekemoer}, Anton M. and {Pirzkal}, Norbert and {Somerville}, Rachel S. and {Yung}, L.~Y. Aaron and {Behroozi}, Peter and {Ferguson}, Harry and {Giavalisco}, Mauro and {Grogin}, Norman and {Hathi}, Nimish and {Hutchison}, Taylor A. and {Jung}, Intae and {Kocevski}, Dale and {Kawinwanichakij}, Lalitwadee and {Rojas-Ruiz}, Sof{\'\i}a and {Ryan}, Russell and {Snyder}, Gregory F. and {Tacchella}, Sandro},
        title = "{A Census of the Bright z = 8.5-11 Universe with the Hubble and Spitzer Space Telescopes in the CANDELS Fields}",
      journal = {ApJ},
         year = 2022,
        month = mar,
       volume = {928},
       number = {1},
          eid = {52},
        pages = {52},
          doi = {10.3847/1538-4357/ac3aed},
archivePrefix = {arXiv},
       eprint = {2106.13813},
 primaryClass = {astro-ph.GA},
       adsurl = {https://scixplorer.org/abs/2022ApJ...928...52F}
}

@ARTICLE{Inoue2014MNRAS.442.1805I,
       author = {{Inoue}, Akio K. and {Shimizu}, Ikkoh and {Iwata}, Ikuru and {Tanaka}, Masayuki},
        title = "{An updated analytic model for attenuation by the intergalactic medium}",
      journal = {MNRAS},
         year = 2014,
        month = aug,
       volume = {442},
       number = {2},
        pages = {1805-1820},
          doi = {10.1093/mnras/stu936},
archivePrefix = {arXiv},
       eprint = {1402.0677},
 primaryClass = {astro-ph.CO},
       adsurl = {https://scixplorer.org/abs/2014MNRAS.442.1805I}
}
\bibliographystyle{aasjournal}

\end{document}